%% file: main.tex
\documentclass[runningheads]{llncs}
\author{Pablo Castellanos~García\inst{1,2}\orcidID{0009-0001-6396-7791} \and
  Ignacio Cascudo\inst{1}\orcidID{0000-0001-5520-5386} \and
  Dario Fiore\inst{1}\orcidID{0000-0001-7274-6600} \and
  Niki Vazou\inst{1}\orcidID{0000-0003-0732-5476}}

\institute{IMDEA Software, Madrid, Spain \\
    \email{\{pablo.castellanos, ignacio.cascudo, dario.fiore, niki.vazou\}@imdea.org}
 \and
Universidad Politécnica de Madrid, Madrid, Spain}

\title{\plink{}: Verified Constraint Generation for the \plonk{} zkSNARK}

\newcommand{\citet}[1]{\cite{#1}} %% need to turn it manually....

\usepackage[T1]{fontenc}
\usepackage{graphicx}
\usepackage{amsmath,amssymb,amsfonts}
\usepackage{hyperref}
\usepackage{booktabs}
\usepackage{xspace}
\usepackage{xcolor}
\usepackage[normalem]{ulem}
\usepackage[inference]{semantic}
\usepackage{subcaption}
\usepackage[textsize=tiny]{todonotes}
\usepackage{cleveref}
\usepackage[frozencache,cachedir=_minted]{minted}
\usepackage[inline,shortlabels]{enumitem}
\usepackage{tikz}
\usepackage{pgfplots}
\usepackage{wrapfig}
\usepackage{float}
\usepackage{newunicodechar}
\usepackage{upgreek}
\setminted{fontsize={\fontsize{8}{10}\selectfont}}

\setnamespace{0.2em}

\newunicodechar{ρ}{\(\uprho\)}
\newunicodechar{τ}{\(\uptau\)}

\usepackage{commands}

\begin{document}
\maketitle
\input{abstract}

\input{introduction}
\input{overview}
\input{language}

\input{security}
\input{implementation}
\input{benchmarks}
\input{related}
\input{conclusion}

\section{Acknowledgments}
We thank the anonymous reviewers for their insightful comments and suggestions. % Do we have anyone else?
This work was funded by the grants Excellence Seal María de Maeztu (CEX2024-001471-M) and ESPADA (PID2022-142290OB-I00), funded by MICIU/AEI/10.13039/501100011033;
the ERC Grant CRETE (GA 101039196);
and the ERC Grant PICOCRYPT (GA 101001283).
Views and opinions expressed are however those of the authors only and do not necessarily reflect those of the European Union or the European Research Council; neither of which can be held responsible for them.

\bibliography{refs}

% Fix links to the appendices:
% Source - https://tex.stackexchange.com/a/338437
% Posted by Laurent Jacques, modified by community. See post 'Timeline' for change history
% Retrieved 2026-09-23, License - CC BY-SA 3.0
\renewcommand{\theHsection}{A\arabic{section}}

\appendix
\input{typing}
\input{semantics}
\input{labeling}
\input{compilation}
\input{proof-efforts}

\end{document}

%% file: abstract.tex
\begin{abstract}
  A zkSNARK is a cryptographic primitive that allows a \emph{prover} to convince a \emph{verifier}
  that they know some private piece of information satisfying a given mathematical relation \(\R\);
  however, zkSNARKs require that this relation \(\R\)
  is encoded as an algebraic \emph{constraint system}, where each constraint is a polynomial equation.
  Such an encoding is as low-level and unintuitive as machine code, making writing the equations tedious and error-prone.
  For this reason, high-level Domain-Specific Languages (DSLs) have been developed
  to specify the relations and translate them into algebraic constraints.
  However, even with these high-level DSLs,
  users can still write incorrect programs or correct programs can be compiled
  to an incorrect constraint system; in either case,
  the resulting constraint system may be exploited by malicious users.

  In this paper we present a \emph{Programming Language for INtegrity and Knowledge}
  (\plink{}), a novel formally verified and strongly-typed
  DSL for encoding relations as constraint systems for \plonk{}, a widely used zkSNARK.
  \plink{} relies on \emph{refinement types} to both
  formally specify and statically verify high-level DSL programs
  and certify the equivalence between the user-written program and the produced
  constraint system.
  We use \plink{} to implement the Poseidon2 and SHA-256 hash functions and formally verify
  some of their components, showing that it is expressive enough to encode
  commonly used cryptographic functions. %  in zkSNARK applications.
\end{abstract}

%% file: introduction.tex
\section{Introduction}\label{sec:introduction}

A Zero-Knowledge Proof (ZKP) system is a cryptographic primitive
that allows one party (the \emph{prover}) to convince another (the \emph{verifier})
that they know some private piece of information satisfying a given property---in
the form of a mathematical relation \(\R\)---without revealing any other information aside from this fact.
A powerful class of ZKPs are \emph{Zero-Knowledge Succinct Non-Interactive Arguments of Knowledge (zkSNARKs)}. One of their key features is their general-purpose expressiveness, which enables proving any NP relation \(\R\). This versatility has led to the widespread adoption of zkSNARKs across various domains, such as scalability in blockchains~\cite{mina,rollup}, privacy-preserving cryptocurrencies and smart contracts~\cite{zcash,aleo}, and machine learning~\cite{vCNN,sumcheck-ml,deepprove}.

The cryptographic protocols implementing zkSNARKs
require that the relation \(\R\) to be proven is encoded as an \emph{arithmetic circuit},
which is generally described by an algebraic \emph{constraint system} (\CS)
in a large finite field, where each constraint is a polynomial equation.
Such an encoding is very low-level and very different from the mental model that
developers have, roughly analogous to machine language,
which makes writing the equations unintuitive, tedious, and error-prone.
This state of affairs has sparked interest---both in academia and in the industry---in
developing high-level Domain-Specific Languages (DSLs) to specify the relations
and \emph{compilers} to translate them into algebraic constraints~\cite{circom},
in a process known as \emph{arithmetization}.

Even when using these high-level DSLs,
it is easy for practitioners without a strong background in cryptography
to end up with incorrect \CSs.
This is problematic because these incorrect constraints can be exploited by
a malicious user to bypass the security guarantee of the zkSNARK,
constructing convincing proofs of false statements.
In recent work, Chaliasos et al.~\cite{zk-vul} carried out the first
systematic study of known vulnerabilities in ZKP systems, providing a taxonomy
for classifying them and pointing out some common pitfalls.
Of the 141 vulnerabilities they analyzed, 99 were related to errors in the
\textbf{description} (or programming) of the arithmetic circuit on the part of the developer
and 6 were related to bugs in the \textbf{compilation} of the description (as a DSL program)
into the actual constraints, which are both part of the arithmetization process.

To help mitigate these kinds of vulnerabilities in ZKP systems, there is an increasing interest
in applying formal methods to the underlying problem of encoding mathematical relations
as systems of polynomial equations~\cite{coda,leo,clap,distilling-constraints}.

In this work, we focus on the \plonk{}~\cite{plonk} zkSNARK,
which is a popular protocol due to its efficient prover performance and constant-size proofs.
Notably, \plonk{} is currently adopted in many systems---e.g.,
Zcash~\cite{zcash}, Mina~\cite{mina}, Polygon~\cite{polygon}, zkSync~\cite{zksync},
the Dusk Network~\cite{dusk}, Anoma~\cite{anoma}, and Midnight~\cite{midnight}---where it
plays a crucial role in securing significant financial assets, making the need for
high-assurance guarantees on the correctness of its \CSs urgent.

Concretely, we introduce a novel DSL called \plink{}
(\emph{Programming Language for INtegrity and Knowledge})
that assists in the correct arithmetization process for the \plonk{} zkSNARK.
\plink{} is a formally verified, strongly typed, and declarative programming language
based on \emph{refinement types}~\cite{refinement-types}. As such,
it helps to mitigate common vulnerabilities in ZK proof systems
in two ways:
firstly, as a typed and high-level language, it facilitates
a correct description of the arithmetic circuit. % removed double negation
Further, it offers the necessary infrastructure for the users of the language to
formally verify programs written in it through the use of
refinement types, by adding precise specifications
to the code in the form of logical predicates to be checked automatically at compile time.
By relying on such an expressive type system one can, for example, define
domain-specific function pre-conditions, enforce consistency of internal data,
or express that a given function on vectors returns a permutation of its input.
This way, the compiler assists in the detection of errors in the \textbf{description} of the circuit (following the taxonomy of \citet{zk-vul}).
Secondly, it provides strong, formal guarantees that the compiler correctly
encodes the user-written program as polynomial equations: we mechanically prove using
Liquid Haskell~\cite{liquid-haskell}---a program verifier for Haskell based
on refinement types---that the \plink{} compiler
preserves the satisfiability of the constraints, eliminating the chance of errors in their \textbf{compilation}.

To summarize, this work makes the following key contributions:
\begin{itemize}[leftmargin=*,nosep]
\item We introduce \plink, a strongly typed, declarative DSL embedded in Haskell
  for describing arithmetic circuits
  to be compiled down to \plonk{} constraints, assisting developers in
  the arithmetization process for \plonk{} (\S~\ref{sec:language}).
\item We define and mechanize, using Liquid Haskell,
  the security properties of the \plink{} compiler;
  notably, semantics is preserved by both
  the translation (\S\S~\ref{sec:correct-labeling},~\ref{sec:correct-compiler})
  and the optimization passes (\S~\ref{sec:optimizations}) (inlining is fully formalized, while CSE only partially),
  guaranteeing that the soundness of the \plonk{} protocol is preserved.
  Importantly, these correctness proofs---around 4.5K lines of
  Liquid Haskell code taking 50 minutes to verify---refer to the actual implementation of the compiler,
  and not a model of it in an external proof assistant.
\item We show how Liquid Haskell's refinement types allow to
  \emph{formally specify} various properties of the
  implemented program that can then be \emph{statically verified}
  (\S~\ref{sec:formal}).  For instance, one can formally verify that the length
  of a vector is a multiple of 512 or prove full functional correctness of a \texttt{rotation} function.
  Crucially, such properties get propagated to the generated constraints
  (\S~\ref{sec:formal}).

\item We evaluate \plink{} by implementing
  two cryptographic hash functions and formally verifying some of their components
  (\S~\ref{sec:benchmarks}). % , given that hash functions are some of the cryptographic
  %primitives most commonly used in zkSNARKs.
  We have chosen Poseidon2~\cite{poseidon2}---a recently proposed family of
  hash functions that is designed to be \emph{arithmetization-friendly}---and
%  which has earned it popularity in the field of ZK proof systems---and
  SHA-256---a standard and widely used hash function
  that is challenging to arithmetize.
 % which poses particular problems for arithmetization.
  The implementation requires
  1680 lines of Haskell code with Liquid Haskell annotations:
   1140 for Poseidon2, 250 for SHA-256 and 290 for the library functions,
   which verify in 100 seconds.
\end{itemize}

Next, in \S~\ref{sec:overview}, we give background
on \plonk{} and refinement types and an overview of \plink{},
in \S~\ref{sec:implementation}, we discuss  implementation details, and in \S~\ref{sec:related}, we
compare \plink{} with other formally verified DSLs. %that apply formal methods.
%to the problem of encoding mathematical relations as systems of polynomial equations.

%% file: overview.tex
\section{\plonk{} background \& \plink{} Overview}\label{sec:overview}

We begin with a brief outline of the proving process in the \plonk{}
zkSNARK (\S~\ref{sec:zkSNARK-story})
and motivate the need for a high-level DSL
with an illustrative example
(\S~\ref{sec:arithmetization-example}).
Then, we write this example in the \plink{} language in \S~\ref{sec:plink-example} and
we conclude with an overview of the design of the \plink{} compiler
(\S~\ref{sec:approach}).

% overview (talk):
\subsection{Proving with the \plonk{} zkSNARK}\label{sec:zkSNARK-story}
ZKPs are a powerful cryptographic primitive that enables
a \emph{prover} to convince a \emph{verifier} that
they know some \emph{secret witness} \(x\) such that \(\R(x;y)\) holds, where
\(y\) is a publicly known value and \(\R\) is a previously agreed-upon relation.
The two main security properties of ZKPs are \emph{soundness}
(proofs for invalid statements are accepted only with
negligible probability) and \emph{zero-knowledge}
(the verifier learns no information about the prover's secret beyond the
fact that the statement is true).
zkSNARKs are an important class of ZKPs that
are \emph{general-purpose} (they can prove any relation \(\R\) computable in
polynomial time). % \footnote{zkSNARKs also satisfy two additional properties less relevant to our work: non-interactivity (the prover sends a single message (the proof) to the verifier) and short proofs (their size grows at most polylogarithmically with the size of \(\R\)).}
The protocols implementing zkSNARKs require that the
relation \(\R\) is encoded as an
\emph{algebraic constraint system (\CS)};
in the case of \plonk{}, this is a system of equations as in~\eqref{eq:plonk},
where the coefficients and variables range over some (large) finite field.
%\(\F\).
\begin{equation}
  \label{eq:plonk}
  q_L \cdot x_a + q_R \cdot x_b + q_O \cdot x_c + q_M \cdot (x_a \cdot x_b) + q_C = 0,
\end{equation}

Such \CSs are best understood as describing an \emph{arithmetic circuit}:
each \emph{gate} in the circuit is described by a constraint
while the \emph{wires} connecting the gates are represented by variables.
By choosing appropriate values for the coefficients, equations like~\eqref{eq:plonk}
can encode a wide variety of operations; e.g., setting
\((q_L, q_R, q_O, q_M, q_C) = (1,1,-1,0,0)\) encodes addition and
\((q_L, q_R, q_O, q_M, q_C) = (0,0,-1,1,0)\) multiplication.
Picturing \CSs as arithmetic circuits makes reasoning about them
%and composing them in a meaningful way
much easier (see \cref{fig:circuit}).
Under this mental model, each gate has two \emph{input wires}
and one \emph{output wire},
even if, strictly speaking, the underlying constraints do not have ``inputs'' or ``outputs''.

\begin{figure}[t]
  % \centering
  \begin{subfigure}[c]{0.4\textwidth}
    \centering
\begin{tikzpicture}[scale=1.0, every node/.style={font=\scriptsize}]
  % Coordinates
  \coordinate (plus)  at (0,0);       % ⊕ node
  \coordinate (x1)    at (1.5, 0.25); % X1 top left
  \coordinate (times) at (1.5,-0.25); % × node
  \coordinate (x3)    at (3, 0.0);    % X3 top right
  \coordinate (x4)    at (3,-0.5);    % X4 bottom right
  \coordinate (stub)  at (-0.7,0);    % small input line to the ⊕

  % Edges
  \draw (stub) -- node[left, red, below] {0} (plus);
  \draw (plus) -- node[midway, red, above] {1} (x1);
  \draw (plus) -- node[midway, red, below] {2} (times);
  \draw (times) --  node[midway, red, above] {3}(x3);
  \draw (times) --  node[midway, red, below] {4} (x4);

  % Nodes
  \node[draw, circle, fill=white, inner sep=0.8pt] at (plus) {$+$};
  \node[draw, circle, fill=white, inner sep=0.8pt] at (times) {$\times$};

  % External variables
  \node[draw, circle, fill=white, inner sep=0.8pt] at (x1) {$x_1$};
  \node[draw, circle, fill=white, inner sep=0.8pt] at (x3) {$x_3$};
  \node[draw, circle, fill=white, inner sep=0.8pt] at (x4) {$x_4$};
\end{tikzpicture}
  \end{subfigure}%
  \begin{subfigure}[b]{0.7\textwidth}
    \centering
    \[
      \begin{cases}
        1 \cdot x_{\wlabel{1}} + 1 \cdot x_{\wlabel{2}} - 1 \cdot x_{\wlabel{0}} +
        0 \cdot (x_{\wlabel{1}} \cdot x_{\wlabel{2}}) + 0 = 0 \\
        0 \cdot x_{\wlabel{3}} + 0 \cdot x_{\wlabel{4}} - 1 \cdot x_{\wlabel{2}} +
        1 \cdot (x_{\wlabel{3}} \cdot x_{\wlabel{4}}) + 0 = 0
      \end{cases}
    \]
  \end{subfigure}
  \caption{Arithmetic circuit and \CS for the relation
    ``\(x_0 = x_1 + x_3 \cdot x_4\)''}\label{fig:circuit}
\end{figure}

Proof systems like zkSNARKs consist of two algorithms
\(P\) and \(V\), where
\begin{itemize}[leftmargin=*,nosep]
\item \(P\) takes as arguments a pair \((x,y)\) and produces a proof \(\pi\), and
\item \(V\) takes a public value \(y\) and a proof \(\pi\)
  and outputs either \texttt{accept} or \texttt{reject}
\end{itemize}
and where both \(P\) and \(V\) have access to the \CS \(C\)
encoding the relation \(\R\).
The security of the cryptographic protocol relies on the
assumption that the verifier \(V\) \emph{trusts the \CS} \(C\).
However, \(C\) is  too
low-level. %  and far from the intuitive description of the relation \(\R\);
If the verifier instead wishes to only trust the relation \(\R\), it is crucial
that \(C\)  is \emph{equivalent}
to \(\R\), in the sense that knowing a pair \((x,y) \in \R\) is equivalent to
knowing a solution to the \CS. %  and vice versa.

Solutions to the \CS are relevant because
zkSNARKs are designed so that an accepted proof
can be constructed with knowledge of a solution (which includes the private value \(x\)),
but it is computationally infeasible to construct if such a solution
does not exist or is not known by the prover.
Such solutions take the form of a mapping from variables to their values.
The prover \(P\) needs the values of all variables,
but in practice many of these can be computed from just a few; for convenience,
it is common that DSLs for describing arithmetic circuits define a \emph{witness generator}
to help in computing these values when possible~\cite{circom,coda}.

\subsection{Motivating example}\label{sec:arithmetization-example}
We claim that the following \CS is one possible encoding of the
``addition modulo 32'' relation
\(\R(x_4; x_1, x_2) \eqdef x_4 \equiv x_1 + x_2 \pmod{32}\)
using \plonk{}'s constraints, assuming \(0 \leq x_1, x_2 < 32\)
(in fact, it is the encoding produced by the \plink{} compiler \(\C\) described
in \S~\ref{sec:translations}):
$$\small
\begin{array}{r@{\;}c@{\;}r@{\;}c@{\;}l@{\;}c@{\;}l@{\;}c@{\;}c@{\;}c@{\;}c@{\quad}c@{\quad}c}
  -1\cdot x_{0} &+& 0\cdot x_{0} &+& 0\cdot x_{0} &+& 1\cdot x_{0}\cdot x_{0} &+& 0 &=& 0 &&
  \eqa % \label{x0-bool}
  \\
  1\cdot x_{1} &+& 1\cdot x_{2} &-& 1\cdot x_{3} &+& 0\cdot x_{1}\cdot x_{2} &+& 0 &=& 0 &&
  \eqb % \label{x3=x1+x2}
  \\
  1\cdot x_{4} &+& 32\cdot x_{0} &-& 1\cdot x_{3} &+& 0\cdot x_{4}\cdot x_{0} &+& 0 &=& 0&&
  \eqc %\label{x3=x4+32x0}
  \\
  1\cdot x_{6} &+& 2\cdot x_{13} &-& 1\cdot x_{4} &+& 0\cdot x_{6}\cdot x_{13} &+& 0 &=& 0 &&
  \eqd % \label{x4=x6+2x13}
  \\
  1\cdot x_{7} &+& 2\cdot x_{12} &-& 1\cdot x_{13} &+& 0\cdot x_{7}\cdot x_{12} &+& 0 &=& 0 &&
  \eqe % \label{x13=x7+2x12}
  \\
  1\cdot x_{8} &+& 2\cdot x_{11} &-& 1\cdot x_{12} &+& 0\cdot x_{8}\cdot x_{11} &+& 0 &=& 0 &&
  \eqf % \label{x12=x8+2x11}
  \\
  1\cdot x_{9} &+& 2\cdot x_{10} &-& 1\cdot x_{11} &+& 0\cdot x_{9}\cdot x_{10} &+& 0 &=& 0 &&
  \eqg % \label{x11=x9+2x10}
  \\
  % -1\cdot x_{6}  + 0\cdot x_{6}  + 0\cdot x_{0} + 1\cdot x_{6}\cdot x_{6}   + 0 = 0 &
  % \eqh % \label{x6-bool}
  % \\
  % -1\cdot x_{7}  + 0\cdot x_{7}  + 0\cdot x_{0} + 1\cdot x_{7}\cdot x_{7}   + 0 = 0 &
  % \eqi % \label{x7-bool}
  % \\
  % -1\cdot x_{8}  + 0\cdot x_{8}  + 0\cdot x_{0} + 1\cdot x_{8}\cdot x_{8}   + 0 = 0 &
  % \eqj % \label{x8-bool}
  % \\
  % -1\cdot x_{9}  + 0\cdot x_{9}  + 0\cdot x_{0} + 1\cdot x_{9}\cdot x_{9}   + 0 = 0 &
  % \eqk % \label{x9-bool}
  % \\
  % -1\cdot x_{10} + 0\cdot x_{10} + 0\cdot x_{0} + 1\cdot x_{10}\cdot x_{10} + 0 = 0 &
  % \eql % \label{x10-bool}
  -1\cdot x_{i} &+& 0\cdot x_{i} &+& 0\cdot x_{0} &+& 1\cdot x_{i}\cdot x_{i} &+& 0 &=& 0 & \text{ for } i \in \{6,\dots,10\}&
  \eqh % \label{x10-bool}
\end{array}
$$
Each equation encodes either an intermediate step in the computation,
or a constraint to ensure the rest of the equations do not have
``too many'' solutions.

Concretely, equation~\eqb forces the intermediate variable \(x_3\)
to have the value \(x_1 + x_2\), while equation~\eqc says that
\(x_3 = x_4 + 32 \cdot x_0\), where \(x_0\) (whether there is an overflow in the sum)
is constrained by equation~\eqa to have a \emph{boolean} value, i.e. either 0 or 1.
Meanwhile, equations~\eqd--\eqg force \(x_4\)
to be the binary expansion of a vector \(x_{10}x_9x_8x_7x_6\), i.e.
\(2^4x_{10} + 2^3x_9 + 2^2x_8 + 2^1x_7 + 2^0x_6\),
and equation~\eqh makes sure that all of
\(x_6,x_7,x_8,x_9,x_{10}\) are boolean. Together, these equations mean that
\(x_4\) can be written using 5 \emph{bits}, and therefore \(0 \leq x_4 < 32\).

Thus, \eqa--\eqh are encoding \(x_4 \equiv x_1 + x_2 \pmod{32}\) as the conditions \eqref{eq:ex-program}:
\begin{equation}
  \label{eq:ex-program}
 % \begin{cases}
    x_1 + x_2 = x_4 + 32 \cdot x_0 \qquad
    x_0 \in \{0,1\} \qquad
    0 \leq x_4 < 32.
  % \end{cases}
\end{equation}
%which are indeed equivalent to .

The main challenge in formally defining what it means for a \CS
like~\eqa--\eqh to \emph{encode} a relation like
\(x_4 \equiv x_1 + x_2 \pmod{32}\) is that, in the mathematical relation, only the
input and output values (\(x_1,x_2,x_4\)) are relevant, while the \CS
necessarily involves all of the intermediate values.
Furthermore, it is sometimes the case that some intermediate variables may take
several possible values while satisfying the overall mathematical relation.
In this setting, we say that a \CS $C$ correctly encodes
a relation $\mathcal{R}$ when
\begin{enumerate*}[(1)]
\item all related values in $\mathcal{R}$ can be extended to values
  for the intermediate variables that satisfy $C$ and
\item any solution to $C$ can be restricted
  to the exposed variables to obtain related values that are in $\mathcal{R}$.
\end{enumerate*}

\subsection{\plink{}}\label{sec:plink-example}
\begin{figure}[t]
  \centering
\begin{minted}{haskell}
{-@ addMod32 :: x:FieldDSL p -> y:FieldDSL p -> PlinkST p (FieldDSL p) @-}
addMod32 :: Field p => DSL p -> DSL p -> PlinkST p (DSL p)
addMod32 x y = do
  let v = VAR "overflow" TBool
  let s = VAR "sum" TF
  witnessGenHint v (\x y -> if x + y < 32 then 0 else 1) x y
  witnessGenHint s (\x y -> (x + y) `mod` 32) x y
  assert $ (x `ADD` y) `EQA` (s `ADD` ((BoolToF v) `MUL` CONST 32))
  withNBits 5 s -- s can be encoded using 5 bits, so 0 <= s < 32
  return s
\end{minted}
  \caption{\small \plink{} program that returns \(x + y \pmod{32}\)}\label{fig:ex-plink}
\end{figure}
In \plink{}, the conditions~\eqref{eq:ex-program}
are written as shown in~\cref{fig:ex-plink}, where
\hask{addMod32} (a Haskell function) takes two inputs
and returns their modular addition \texttt{sum}.
The most important lines are 8--9, which are a direct
translation of the constraints from~\eqref{eq:ex-program}; however, since the result
\texttt{sum} and the additional variable \texttt{overflow} are not given as part of the input, they
must first be declared as in lines 4--5.

The first two constraints are straightforward to encode with \plink{} operators.
The third, on the other hand, is a bit more involved and it is so common
that we defined \texttt{withNBits}, a library function
that adds the necessary constraints
to ensure that its second argument \texttt{s}
(representing the modular sum) can be written as a 5-bit number, and it does this
by introducing a vector of binary values and asserting that \texttt{s} is
equal to its binary expansion.

The lines 6--7 define \emph{hints} for the witness generator; since the
variables \texttt{v} and \texttt{s} are declared locally, the only way
to compute their value is by defining it in relation to the value of the input
variables \texttt{x} and \texttt{y}. With these hints, the compiler can
automatically compute the value of all the intermediate values (\emph{witnesses})
that are mentioned in the constraints~\eqa--\eqh
just by knowing the values of the input variables, which would be provided by
the prover.

Finally, line 10 ``returns'' the variable that represents the modular addition
so it is available elsewhere (either for its value or to be composed
within another \plink{} expression).
Types are defined in lines 1--2, but for now let us focus on
line 2, which defines the \emph{Haskell} type of \texttt{addMod32}:
it takes two \plink{} expressions (two Haskell values of type \hask{DSL p}) and returns
a third expression that carries some \emph{assertions} with it
(to carry the assertions, we implement the \hask{PlinkST p} writer monad).
The type parameter \texttt{p} represents the underlying finite field of the \CS.
It is constrained with the type class \hask{Field p}, defined as
\hask{(Fractional p, Integral p, Ord p)}. These three constraints are sufficient
to encode the finite field requirement; in the implementation, we instantiate
them with the \texttt{PrimeField} datatype from the \texttt{finite-field}
library~\cite{finite-field}.

The arguments \texttt{x} and \texttt{y} and the result \texttt{s} represent \plink{}
expressions of type ``field''; line 1 encodes this restriction using refinement types.

\paragraph{Refinement types in \plink{}}
\plink{} has a simple type system, with only support for field elements, booleans and vectors;
still, it benefits from the expressiveness of \emph{refinement types} by being implemented
as an embedded DSL in Liquid Haskell.
% and relying on its powerful type system.

Liquid Haskell~\cite{liquid-haskell} is a formal verifier
that checks that the Haskell code satisfies the refinement types
specifications written within comments of the form \hask{{-@ ... @-}}.
\emph{Refinement types}~\cite{refinement-types} constrain existing types
with logical predicates, allowing the programmer to express  precise properties
not captured by the base type system.
In \plink{}, refinement types serve to
encode the types of \plink{} expressions
as well as functional correctness properties.
%and prove many interesting properties about the code.

As an example, type annotations in \plink{} are written by
\emph{refining} the base \texttt{DSL} syntactic category, representing expressions,
with the type of the expression. For instance, \hask{FieldDSL p} is just an alias
for ``\hask{DSL p} with a type of \emph{field}''---or, formally,
\hask{{v:DSL p | typed v TF}}---and \plink{} type checking is reduced to
refinement type checking in Liquid Haskell.

\label{fig:append}
Refinement types are also used in \plink{} to add a postconditions to functions.
For instance, consider a function that concatenates
two \plink{} vectors.
\begin{minted}{haskell}
{-@ vAppend :: τ:Ty -> u:VecDSL p τ -> v:VecDSL p τ 
            -> {w:VecDSL p τ | vlen w = vlen u + vlen v} @-}
vAppend :: Ty -> DSL p -> DSL p -> DSL p
vAppend τ (NIL _)     ys = ys
vAppend τ (CONS x xs) ys = CONS x (vAppend τ xs ys)
\end{minted}
The \emph{refinement type} (lines 1--2) states that,
given two programs \texttt{u} and \texttt{v} that are vectors of \texttt{t},
the function \texttt{vAppend} will return another vector \texttt{w} such that
its length is the sum of the lengths of \texttt{u} and \texttt{v}.
When compared to the base type signature \hask{Ty -> DSL p -> DSL p -> DSL p},
the refinement type signature encodes much more information about the function
\texttt{vAppend}: not only the types of its arguments and result
(all vectors of \texttt{t}), but also about its behavior.
Since the compiler will check that the body of \texttt{vAppend} indeed satisfies
the specification, we get a high degree of confidence that it is implemented correctly. \S~\ref{sec:formal} presents some more examples of properties that
can be verified with refinement types.

%\begin{figure}[t]
%  \centering
%  \inputminted[frame=single,linenos,numbersep=0.5em]%%{haskell}{code/vAppend.hs}
%  \caption{\small\plink{} implementation of \texttt{vAppend}}\label{fig:append}
%\end{figure}

Apart from these two use cases (expressing \plink{}'s types and enforcing functional
correctness of the Haskell functions), we use
Liquid Haskell as a theorem prover to mechanically prove the correctness of the compiler.

\subsection{Our approach}\label{sec:approach}
\begin{figure}[t]
  \centering
  \input{pipeline}
  \caption{\small\plink{} Arithmetization Pipeline}\label{fig:arithmetization}
\end{figure}

In the \plink{} arithmetization pipeline (\cref{fig:arithmetization}), the first step is describing
the arithmetic circuit on the part of the user.
This step essentially amounts to coming up with a set of conditions
like in~\eqref{eq:ex-program}; in this respect, \plink{} provides some
assistance by letting the user write programs in a typed DSL as well as
formal specifications through Liquid Haskell's refinement type system.

The second step of the arithmetization pipeline (the first compiler pass)
consists primarily of annotating the high-level \plink{} program such that
every subexpression is given a label, producing a \plinkIR{} term that describes an arithmetic circuit
like the one in~\cref{fig:circuit}. Each label corresponds to a variable
in the generated \CS, which is critical in proving that the
translation preserves the semantics: the labels provide the means to reference
the subexpressions of the program, so that a connection with the variables in the
\plonk{} \CS can be established.
The semantics preservation of this labeling pass is formalized in \S~\ref{sec:correct-labeling}.
Additionally, syntactic sugar is removed in this phase and standard compiler optimizations are applied,
as described in~\S~\ref{sec:cse}.

Finally, the last step is compiling the labeled intermediate representation
down to the \CS in the format expected by the \plonk{} protocol,
as in equations~\eqa--\eqh.
\S~\ref{sec:correct-compiler} presents the theorem stating that the compilation phase preserves the language semantics.

\plink{} is designed to ensure that \plonk{}'s soundness is
propagated to the levels closer to the user.
Firstly, \plonk{} guarantees that, with overwhelming probability,
a prover that is able to construct a valid proof does indeed know a solution to the \CS.
Secondly, \cref{thm:correct-compiler} states that a set of constraints
is satisfiable \textit{iff} its \plinkIR{} representation is satisfiable.
Thirdly, \cref{thm:correct-labeling} states that a \plinkIR{} program is satisfiable
\textit{iff} the assertions in the original \plink{} program are satisfiable.
Combining these three facts, we extend the guarantees of the \plonk{} protocol to the level of the \plink{} DSL:
a prover that can construct a valid proof knows a valuation that satisfies
the assertions in the high-level program, with overwhelming probability.
%Even if it is not possible to fully certify that the mathematical relation \(\R\)
%is correctly encoded in the high-level \plink{} program,
%our verified implementation % relies on Liquid Haskell's refinement and \plink{}'s type system
%to rule out many common mistakes.

%% file: pipeline.tex
\sf
\begin{tikzpicture}[->, thick, scale=0.35,
      box/.style={draw, minimum width=2cm, minimum height=1.2cm, align=center},
      bbox/.style={draw=blue, font=\small, text=blue, fill=blue!20, rounded corners, minimum width=1cm, minimum height=0.8cm, align=center}
]

% Axes
\draw[->, draw=gray!60] (0,0) -- (0,10) node[midway, rotate=90, above, text=gray!60,scale=0.8] {Abstraction level};
\draw[->, draw=gray!60] (0,0) -- (27,0) node[midway, below, text=gray!60,scale=0.8] {Arithmetization pipeline};

% Boxes
\node[box,scale=0.7] (box1) at (3,8) {What the user\\has in mind};
\node[box,scale=0.7] (box2) at (9,6) {\plink\\{\footnotesize(high-level DSL)}};
\node[box,scale=0.7] (box3) at (15,4) {\plinkIR\\{\footnotesize (arithmetic circuits)}};
\node[box,scale=0.7] (box4) at (21,2) {Constraint\\ System};
\node[bbox,scale=0.7] (box5) at (25.5,2) {\plonk\ is\\ Sound};

\draw[->] (box1.south) .. controls +(1,-0.7)  ..   (box2.west);
\draw[->] (box2.south) .. controls +(1,-0.7)
                       .. node[below, xshift=-20pt, yshift=-1pt, align=left,scale=0.7]
                             {\footnotesize{\shortstack{remove syntactic sugar \\ and assign labels}}}
                             (box3.west);
\draw[->] (box3.south) .. controls +(1,-0.7)
                       .. node[below, xshift=-10pt, yshift=-1pt, align=left,scale=0.7]
                             {\footnotesize{\shortstack{equations that relate \\ the labeled terms}}}
                             (box4.west);
\draw[->, blue] (box5.west) -- (box4.east);
\draw[->, blue] (box4.north) .. controls +(-0.7,0.7)
                       % Set the font size directly: scaling a TikZ node
                       % displaces the PDF hyperlink rectangle from its text.
                       .. node[above right, align=left,
                               font=\fontsize{6.3}{7.7}\selectfont,
                               inner sep=2.333pt]
                             {\Cref{thm:correct-compiler}}
                             (box3.east);
\draw[->, blue] (box3.north) .. controls +(-0.7,0.7)
                       .. node[above right, align=left,
                               font=\fontsize{6.3}{7.7}\selectfont,
                               inner sep=2.333pt]
                             {\Cref{thm:correct-labeling}}
                             (box2.east);
\draw[->, blue, dotted] (box2.north) .. controls +(-0.7,0.7)
                       .. node[above, xshift=+30pt, align=left,scale=0.7]
                             {\footnotesize{
                              \begin{tabular}{@{}l@{}}
                                  \plink{} DSL's Types \\
                                  Liquid Haskell's Refinement Types
                              \end{tabular}}}
                             (box1.east);
\end{tikzpicture}

%% file: language.tex
\section{The \plink{} Language}\label{sec:language}
In this section, we define the technical aspects of the \plink{} language:
its syntax (\S~\ref{sec:syntax}), types (\S~\ref{sec:typing}),
semantics (\S~\ref{sec:semantics}), compilation procedure (\S~\ref{sec:translations})
and witness generation process (\S~\ref{sec:witness-gen}).
Concretely, the compilation process is carried out in two steps to facilitate
the proof of correctness of the compiler: a first step removes syntactic sugar
and labels all subexpressions with integer indices and a second step
compiles the labeled intermediate representation programs down to a \CS.
For this reason, in addition to the \plink{} language, we describe here
the intermediate representation language \plinkIR{}
as well as the translations from \plink{} to \plinkIR{} and
from \plinkIR{} down to the language of \plonk{}'s \CSs.

\subsection{The \plink{} Syntax}\label{sec:syntax}
The syntax of both the \plink{} and \plinkIR{} languages is presented in~\cref{fig:syntax}.

Top-level \plink{} programs (see~\cref{fig:plink-syntax}) consist of a single expression \(e\)
and a (possibly empty) list of assertions \(\star{a}\) that add restrictions on the
values of the program.
Expressions can be field or boolean constants,
variables (annotated with their type), arithmetic and boolean operations,
equality checks (with a special case for checking equality against the constant 0
for convenience), type casts (from booleans to field values only) and vector literals.
Assertions constrain values to be non-zero, boolean or equal.
Types are field (\tf), bool (\tbool) and vectors of other types.
\plink{} values are either field elements or vectors.

The intermediate representation \plinkIR{} (see \cref{fig:plink-ir-syntax})
is designed to be close to the high-level \plink{} language;
there are, however, four important distinctions:

\begin{enumerate}[leftmargin=*, nosep, wide]
\item Many expressions and assertions are labeled with one or two \textit{wire indices},
\ie integers that represent the \plonk{} variables that appear in the \CS after compilation.
  As such, expressions that do not introduce new \plonk{} variables are not labeled, like type casts \boolToF{} (that are semantically a no-op), empty vectors \nil{} and \emph{cons} expressions (that merely package together expressions).
\item \plinkIR{} expressions additionally include \textit{pointers} (\(\wire{j}\)) to other subexpressions (referred to by the index of their output wire \(j\)), that allow reusing expressions multiple times without introducing redundant constraints.
\item There are no ``top-level'' programs; instead, \plinkIR{} deals with a collection
  of labeled programs, which can be labeled expressions (useful for their values, either
  as output values or to be composed further) or labeled assertions (to constrain
  the possible values of other expressions).
\item Equality checks between expressions are desugared to equality checks of their difference against 0.
  Thus, only one kind of equality check needs to be included in the intermediate representation.
\end{enumerate}
\input{syntax}

These features make \plinkIR{} a faithful \emph{textual} description of arithmetic circuits:
gates are described by expressions and how the different subexpressions are composed indicates how the wires are connected.
This way, scalar \plinkIR{} expressions encode single circuits and vector \plinkIR{} expressions encode an isolated arithmetic circuit for each coordinate
(in the sense that they are not \emph{connected}, but they are still allowed to share wires via pointers).

As a convention,
we  use \(j\) to denote the index of the ``output wire'' of a
labeled (scalar) expression \labe, \ie{} the wire holding the value of the expression;
we denote by \(\iota\) the \emph{output wire} function that, when given a labeled scalar expression,
returns its output wire index \(j\). Formally,
\(
  \iota(\wire{j}) \eqdef j, \ \
  \iota(\cc,j) \eqdef j, \ \
  \iota(\var,j) \eqdef j, \ \
  \iota(\labe_1 \mops \labe_2, j) \eqdef j, \ \
  \iota(\labe_1 / \labe_2, w, j) \eqdef j, \ \
  \iota(\isZero{\labe}, w, j) \eqdef j
\).

Note that most labeled expressions in~\cref{fig:plink-ir-syntax}
have only one index, but two of them (division and checking
equality against 0) have an additional one (denoted as \(w\))
that represents a ``witness'' wire, needed to ensure the correct behavior
of the gate.
Note also that labeled assertions do not need an ``output'' index \(j\)
as they produce no results,
and only the \(\mathsf{nonZero}\) assertion needs a ``witness'' wire.

Regarding the use of pointers, we define a well-formedness condition (written \(\wwf[\W]{\labe}\)) expressing that any appearance of a pointer \(\wire{j}\) is preceded by an expression with output wire \(j\) (\cref{fig:wwf}).
This condition is stronger than strictly necessary: since a \CS is a \emph{set} of equations,
the expression with output wire \(j\) may  as well appear later than \(\wire{j}\);
yet it was required by our inductive proofs (cf. \cref{thm:correct-compiler}).
\input{wire-well-formedness}
For example, the expression \(((\var,0) + \wire{0}, 1)\) is well-formed while \((\wire{0} + (\var, 1), 2)\) is not, since \(\wire{0}\) is pointing to the wire \(0\) which does not appear within the expression; also \((\wire{0} + (\var,0), 1)\) is not considered well-formed because the expression with output wire \(0\) appears \emph{after} the pointer.
Note that the notion of well-formedness for expressions naturally extends to  assertions.

\subsection{Typing rules}\label{sec:typing}
\plink{} types are relevant for three main reasons:
\begin{enumerate*}
\item they make it impossible to write certain incorrect programs;
\item they are used to direct the compilation of variables, since a variable
  that is declared as \emph{boolean} is only allowed to take values in \(\{0,1\}\); the only other way to enforce such a restriction would be for the
  programmer to add booleanity assertions manually, which is error-prone; and
\item they allow to state and prove an important invariant, namely that boolean-typed expressions
  only ever take values in \(\{0,1\}\), allowing for more efficient circuits while guaranteeing semantic preservation (cf. \cref{rem:wwf}).
\end{enumerate*}

Well-typed expressions are described with the typing judgment \(e : \tau\),
meaning that expression \(e\) has type \(\tau\); no typing environment
is required since variables are type annotated.
Similarly, well-typed assertions are denoted with the judgment \(\holds{a}\),
meaning that the expressions appearing inside are all well-typed
and have types compatible with the assertion.
The typing rules % for the \plink{} language,
are completely standard and are
presented in appendix~\ref{app:plink-typing}.
It is however worth noting that
variables can only be of \emph{scalar} type,
  that is, either \tf{} or \tbool{}, since \plink{} variables represent
  wires in the arithmetic circuit and these can only be scalars.

  %there are, however, two points worth noting:
%\begin{enumerate}[leftmargin=*,wide,nosep]
%\item Variables must be annotated with a type and this type must be \emph{scalar},
%  that is, either \tf{} or \tbool{}, since \plink{} variables represent
%  wires in the arithmetic circuit and these can only be scalars.
%\item Assertions require \emph{well-typed arguments}
%  even if they are not typed themselves.
%\end{enumerate}

%We note that there are similar typing rules for \plinkIR{} which we omit in the interest of brevity.
%Even though \plinkIR{} programs are not written manually, and thus there is no risk of accidentally writing an ill-typed expression, there is still value in having types in the \plinkIR{} language
%for directing the compilation of variables and for maintaining the invariant about the admissible values of boolean expressions (cf.~\cref{fig:semantics-ir} and~\cref{fig:compilation}).

\subsection{Semantics}\label{sec:semantics}
The semantics for \plink{} is straightforward:
we use the judgment \(\sem{\rho}{e}{v}\) to denote the evaluation of an expression \(e\)
under valuation \(\rho\) to produce a value \(v\),
where valuations \(\rho\) map variable \emph{names} to field values
as defined in~\cref{fig:plink-syntax}.
Simultaneously, it serves to formalize the notion of an assertion \(a\) being satisfied
under a valuation \(\rho\), described with the judgment \(\holds[\rho]{a}\).
The high-level semantics is straightforward and is shown in appendix~\ref{app:semantics}.
The satisfiability relation extends naturally from a single element to a list as
\(\holds[\rho]{\listof{\ass}} \eqdef \forall \ass \in \listof{\ass}, \holds[\rho]{\ass}\).

\plinkIR{} makes use of a second kind of valuations,
\emph{wire valuations} \(\sigma\), that map wire \emph{indices} to field values,
as defined in~\cref{fig:plink-ir-syntax}.
Note that each \emph{wire valuation} \(\sigma\) induces a \emph{function} \(\val\) from \plinkIR{} expressions to values:
\[
  \val(\nil) \eqdef \nil, \qquad
  \val(\labe_1 :: \labe_2) \eqdef \val(\labe_1) :: \val(\labe_2), \qquad
  \val(\labe) \eqdef \sigma(\iota(\labe)).
\]

For example, with a labeled expression like \(\labe \eqdef (\wire{0} + (\var, 1), 2)\)
and a valuation \(\sigma \eqdef \map{0}{3}, \map{1}{4}, \map{2}{7}\),
the output value of \(\labe\) is
\(\val(\labe) = \sigma(\iota(\labe)) = \sigma(2) = 7\).

The notion of ``valuation coherence'' makes explicit how \plinkIR{} programs
relate the values in the wires of an arithmetic circuit:
the semantics of \plinkIR{} programs is not only defined by their \emph{overall}
value in relation to the inputs;
instead, we say that a wire valuation \(\sigma\) is \emph{coherent} with a
labeled expression \(\labe\) (denoted \(\holds[\sigma]{\labe}\))
if the values it assigns to the wires are in the relation defined by the expression.
As before, this semantics induces the notion of an assertion \(\laba\)
being satisfied by a valuation \(\sigma\), written as \(\holds[\sigma]{\laba}\).

The complete definition of the  valuation coherence
relation is in appendix~\ref{app:semantics}; here
we show two representative rules.

\begin{equation*}
  \inference{
    \holds[\sigma]{\labe_1} \quad
    \holds[\sigma]{\labe_2} \\
    \sigma(j) = \val(\labe_1) \mops_{\F} \val(\labe_2)
  }{
    \holds[\sigma]{(\labe_1 \mops \labe_2, j)}
  }[\CBinOp]
  \qquad
  \inference{
    \holds[\sigma]{\labe} \\
    \val(\labe) \cdot \sigma(w) = 1
  }{
    \holds[\sigma]{(\nonZeroA{\labe}, w)}
  }[\CNonZeroA]
\end{equation*}

Rule \CBinOp{} (on the left) states that a valuation satisfies a binary operation when
the value of the result wire is equal to the operation applied to the values of the sub-expressions.
For example, given \(\labe \eqdef (\wire{0} + (\var, 1), 2)\),
the valuation \(\sigma_1 \eqdef \map{0}{3}, \map{1}{4}, \map{2}{7}\)
is coherent with \(\labe\) since \(\sigma_1(0) + \sigma_1(1) = \sigma_1(2)\),
while \(\sigma_2 \eqdef \map{0}{3}, \map{1}{4}, \map{2}{42}\) is not.

Rule \CNonZeroA{} (on the right) is particularly interesting; it states that, in order for
a valuation \(\sigma\) to satisfy the assertion \((\nonZeroA{\labe}, w)\),
the value of the witness wire \(w\) under \(\sigma\) should be the multiplicative inverse
of the value of the expression \(\val(\labe)\), as this inverse exists if and
only if the value is indeed non-zero.

Wire valuations also define the behavior of \CSs.
Given a \CS \(C\), %  (that is, a system of equations as in~\eqref{eq:plonk}),
we say that a wire valuation \(\sigma\) \emph{satisfies} or \emph{is a solution to}
\(C\) (denoted \(\holds[\sigma]{C}\)) if each equation in the system
is satisfied when substituting variables \(x_j\) for \(\sigma(j)\).
Formally, \(\holds[\sigma]{C}\) \ifff,
for each equation in \(C\),
\[q_L \cdot \sigma(a) + q_R \cdot \sigma(b) + q_O \cdot \sigma(c)
  + q_M \cdot (\sigma(a) \cdot \sigma(b)) + q_C = 0.\]
%holds for each equation in the system \(C\).

\subsection{Translations}\label{sec:translations}
A \plink{} program %(containing an expression \(\ee\) and a list of assertions \(\listof{a}\))
is compiled down to a \plonk{} \CS in two stages:
first, it is labeled to obtain a list of \plinkIR{} programs \(\listof{\labp}\),
and then all the \plinkIR{} programs are compiled to obtain a system of equations
in the \plonk{} format.

\paragraph{Labeling}
When labeling a program, the compiler ensures that
all appearances of a variable use the same wire, so that
they share the same value across the arithmetic circuit.
To achieve this, a \emph{labeling environment} \(\Lambda\) is kept
with the wires that have been assigned to the variables.

The labeling process uses the judgment \(\labeling{\Lambda}{p}{\labp}{\Lambda'}\)
to express that, under a labeling environment \(\Lambda\), the program \(p\)
is labeled to produce a list of labeled programs \(\labp\)
together with an updated environment \(\Lambda'\).
We overload the notation to also label
expressions \(\ee\) and assertions \(\ass\).
Additionally, we write a sequential labeling of a list of assertions \(\listof{\ass}\)
with judgments like \(\labelingStar{\Lambda}{\listof{\ass}}{\listof{\laba}}{\Lambda'}\),
which is useful for labeling the assertions of a top-level program.

Most labeling rules are straightforward: they recursively label subexpressions and
use fresh wire indices when needed---%
we show below two representative rules,
while the full definition is in appendix~\ref{sec:labeling}.
For variables not in the environment (rule \LVarB{}),
a fresh index is created and the environment is updated, while
rule \LEq{} is responsible for desugaring equality checks between two expressions.

{
  \small
\begin{equation*}
  \label{eq:labeling-short}
      \inference{\var \notin \dom(\Lambda) \quad j \fresh}{
      \labeling{\Lambda}{\var}{(\var, j)}{\Lambda, \map{\var}{j}}}
      [\LVarB]
      \quad
      \inference{
      \labeling{\Lambda}{\isZero{(\ee_1 - \ee_2)}}{\labe}{\Lambda'}
      }{
      \labeling{\Lambda}{(\ee_1 = \ee_2)}{\labe}{\Lambda'}
      }[\LEq]
\end{equation*}
}

Additionally, labeling is formally proven to satisfy several correctness properties, \eg{} it preserves types, it only produces well-formed expressions (as defined in \cref{fig:wwf}), it never assigns the same wire to different expressions, etc. The precise statements can be found in the mechanization.

\paragraph{Compilation}\label{sec:compilation}
At the second stage, the compilation translates the list of labeled expressions
to a \CS.
The full translation rules are presented in appendix~\ref{app:compilation},
and some representative examples are shown next.
\[
  \begin{array}{rcl}
    \C(\wire{j}) & \eqdef & \epsilon \\
    \C(\var[\tf], j) & \eqdef & \epsilon \\
    \C(\var[\tbool], j) & \eqdef &
    \left\{
      -1 \cdot x_j + 0 \cdot x_j + 0 \cdot x_0 + 1 \cdot (x_j \cdot x_j) + 0 = 0
    \right. \\
    \C(\labe_1 / \labe_2, w, j) & \eqdef &
    \begin{cases}
      \C(\labe_1); \C(\labe_2) \\
      0 \cdot x_{\iota(\labe_2)} + 0 \cdot x_j -1 \cdot x_{\iota(\labe_1)} + 1 \cdot (x_{\iota(\labe_2)} \cdot x_j) + 0 = 0 \\
      0 \cdot x_{\iota(\labe_2)} + 0 \cdot x_w + 0 \cdot x_0 + 1 \cdot (x_{\iota(\labe_2)} \cdot x_w) -1 = 0 \\
    \end{cases} \\
    \C(\labe_1 \lor \labe_2, j) & \eqdef &
    \begin{cases}
      \C(\labe_1); \C(\labe_2) \\
      1 \cdot x_{\iota(\labe_1)} + 1 \cdot x_{\iota(\labe_2)} -1 \cdot x_j -1 \cdot (x_{\iota(\labe_1)} \cdot x_{\iota(\labe_2)}) + 0 = 0
    \end{cases}
  \end{array}
\]

The rule for boolean variables highlights the need of making \plink{} (and \plinkIR{})
a strongly typed language:
since \plonk{} variables
take values in \(\F\), booleans must be encoded as 0 or 1.
The \plink{} compiler achieves this by automatically adding the constraint
\(x_j \cdot (x_j - 1) = 0\),
so the developer does not need to remember to add it manually.
On the other hand, pointers and field-typed variables are only relevant when they are referenced
in some other expression but they do not introduce any constraints by themselves.
The rule for division shows why some labeled expressions need to have an additional
\emph{witness} wire (the rules for \(\mathsf{isZero}\) and \(\mathsf{nonZero}\) follow a similar pattern).
Consider an expression like \(\labe_1 / \labe_2\) which is assigned the output
wire \(j\). Intuitively, there should be a constraint expressing
\(x_{\iota(\labe_1)} / x_{\iota(\labe_2)} = x_j\); since \plonk{}'s constraints
do not support division natively, we could rewrite it as
\(x_{\iota(\labe_1)} = x_{\iota(\labe_2)} \cdot x_j\),
but this poses a problem when \(x_{\iota(\labe_1)} = x_{\iota(\labe_2)} = 0\):
the constraint is satisfied but the program has a division of
zero by zero, so its semantics cannot be satisfied.
The solution is to add an additional constraint enforcing that
\(x_{\iota(\labe_2)}\) is non-zero, which can be achieved by introducing
a ``witness'' wire \(w\) and asserting \(x_{\iota(\labe_2)} \cdot x_w = 1\).

%\begin{remark}
%The \plonk{} zkSNARK expects the coefficients and variable indices grouped together
%by columns, not by rows.
%As an example, the \CS presented above for compiling
%\((\labe_1 \lxor \labe_2, j)\) would be encoded as
%\begin{gather*}
%  \bs{q_L} = \begin{pmatrix}  1 \\ -1 \\ -1 \end{pmatrix}, \quad
%  \bs{q_R} = \begin{pmatrix}  1 \\  0 \\  0 \end{pmatrix}, \quad
%  \bs{q_O} = \begin{pmatrix} -1 \\  0 \\  0 \end{pmatrix}, \quad
%  \bs{q_M} = \begin{pmatrix} -2 \\  1 \\  1 \end{pmatrix}, \quad
%  \bs{q_C} = \begin{pmatrix}  0 \\  0 \\  0 \end{pmatrix}, \\
%  \bs{a} = \begin{pmatrix} \iota(\labe_1) \\  \iota(\labe_1) \\ \iota(\labe_2)\end{pmatrix}, \quad
%  \bs{b} = \begin{pmatrix} \iota(\labe_2) \\  \iota(\labe_1) \\ \iota(\labe_2)\end{pmatrix}, \quad
%  \bs{c} = \begin{pmatrix} j              \\  0              \\ 0             \end{pmatrix}.
%\end{gather*}

%For simplicity, here we present the constraints as mathematical equations,
%since the vectors required by the protocol can always be reconstructed from these.
%\end{remark}

\subsection{Witness generation}\label{sec:witness-gen}
\input{witness-gen}

%% file: syntax.tex
\begin{figure}[t]
  \begin{subfigure}[t]{0.5\textwidth}
\[
\begin{array}{rccl}

\textit{\textbf{Programs}}& \pp
  & ::=
  & \pr{\ee}{\star{\ass}}
\\% [0.03in]

\textit{\textbf{Field Elems.}}& \cc & \in & \F
\\% [0.03in]

\textit{\textbf{Bool Const.}}& \bb & \in & \{\mtrue, \mfalse\}
\\% [0.03in]

\textit{\textbf{Expressions}}& \ee
  & ::=    & \cc \mid \bb \mid \var \mid \ee \mops \ee  \\
  & & \mid & \boolToF{\ee} \mid \isZero{\ee} \\
  & & \mid & \ee = \ee \mid \nil \mid \ee :: \ee
\\% [0.06in]

\textit{\textbf{Operators}}& \mops
  & ::=    & + \mid - \mid \ast  \\
  & &\mid & /\ \mid \lor \mid \land \mid \lxor
\\% [0.03in]

\textit{\textbf{Assertions}}& \ass
  & ::= & \nonZeroA{\ee}
  \mid  \booleanA{\ee} \mid
  \eqlA{\ee}{\ee}
\\% [0.03in]

\textit{\textbf{Types}}& \typ
  & ::= & \tf \mid \tbool \mid \tvec{\typ}{n}
\\% [0.03in]

\textit{\textbf{Values}}& \uu
  & ::= & \cc \mid \nil \mid \uu :: \uu
\\% [0.03in]

\textit{\textbf{Valuation}}& \rho
  & ::= & \0 \mid \rho,\,\map{\var}{\cc}
\end{array}
\]
\caption{\small Syntax of the \plink{} language}\label{fig:plink-syntax}
  \end{subfigure}%
  \begin{subfigure}[t]{0.5\textwidth}
\[
\begin{array}{rccl}

\textit{\textbf{Labeled Prog.}} & \labp
  & ::= & \labe \mid \laba
\\% [0.03in]

\textit{\textbf{Wire Indices}}& j, w &\in & \N
\\% [0.03in]

\textit{\textbf{Labeled Expr.}}& \labe
  & ::=    & \wire{j} \mid (\cc, j) \mid (\bb, j) \\
%   & & \mid & (\cc, j) \mid  (\var, j) \\
  \multicolumn{2}{r}{(\text{for } \mops \neq /)} & \mid & (\var, j) \mid (\labe \mops \labe, j) \\
  & & \mid & (\labe / \labe, w, j) \\
  & & \mid & (\isZero{\labe}, w, j) \\
  && \mid & \nil \mid \labe :: \labe \\
  & & \mid & \boolToF{\labe}
\\% [0.1in]

\textit{\textbf{Labeled Asser.}}& \laba
  & ::=    & (\nonZeroA{\labe}, w) \\
  & & \mid & \booleanA{\labe} \mid \eqlA{\labe}{\labe}
%  & & \mid & \eqlA{\labe}{\labe}
\\% [0.03in]

\textit{\textbf{Labeling Env.}}& \labenv
  & ::=    & \0 \mid \labenv,\,\map{\var}{j}
\\% [0.03in]
\textit{\textbf{Valuation}}& \sigma
  & ::=    & \0 \mid \sigma,\,\map{j}{\cc}
\end{array}
\]
\caption{\small Syntax of the \plinkIR{} Language}\label{fig:plink-ir-syntax}
  \end{subfigure}
  \caption{\small Syntax of the \plink{} and \plinkIR{} languages.}
  \label{fig:syntax}
\end{figure}

%% file: wire-well-formedness.tex
\begin{figure*}[t]

\judgmentheader{Wire well-formedness}{\wwf[\W]{\labe}}
\[
\inference{
  j \in \W
}{
    \wwf[\W]{\wire{j}}
}[\WFPtr]
\qquad
\inference{
}{
    \wwf[\W]{(\var,j)}
}[\WFVar]
\qquad
\inference{
}{
    \wwf[\W]{(\cc,j)}
}[\WFFld]
\]
\[
\inference{
    \wwf[\W]{\labe_1} \quad
    \wwf[\W \cup wires(\labe_1)]{\labe_2}
}{
    \wwf[\W]{(\labe_1 \mops \labe_2, j)} % \ (\text{for } \mops \neq /)
}[\WFBinOp]
\;
\inference{
    \wwf[\W]{\labe_1} \quad
    \wwf[\W \cup wires(\labe_1)]{\labe_2}
}{
    \wwf[\W]{(\labe_1 / \labe_2, w, j)}
}[\WFDiv]
\]
\[
\inference{
}{
    \wwf[\W]{(\bb,j)}
}[\WFBool]
\quad
\inference{}{
    \wwf[\W]{\nil}
}[\WFNil]
\quad
\inference{
  \wwf[\W]{\labe_1}
}{
  \wwf[\W]{\boolToF \labe_1}
}[\WFCast]
\]
\[
\inference{
  \wwf[\W]{\labe_1}
}{
  \wwf[\W]{(\isZero \labe_1, w, j)}
}[\WFZero]
\quad
\inference{
  \wwf[\W]{\labe_h} \quad
  \wwf[\W \cup wires(\labe_h)]{\labe_t}
}{
  \wwf[\W]{\labe_h :: \labe_t}
}[\WFCons]
\]

\caption{\small Pointer well-formedness rules (\(\W\) is the accumulated set of preceding wires)}\label{fig:wwf}
\end{figure*}

%% file: witness-gen.tex
While the semantics and the translations between different languages presented in
\S\S~\ref{sec:semantics},~\ref{sec:translations} are all that is needed
to generate a \CS from a high-level \plink{} program,
in practice knowing the values that each wire takes (the \emph{witnesses})
helps to understand or debug circuits.
As an example, consider the \hask{addMod32 x y} function, defined in \cref{fig:ex-plink};
the witnesses correspond to the values of every intermediate computation (including the output),
such as the plain addition\hask{ x `ADD` y}.
This \plink{} function is labeled to produce the arithmetic circuit shown schematically in \cref{fig:addMod32} (plus additional constraints enforcing \(0 \leq sum < 32\) and \(overflow \in \{0,1\}\), omitted from the figure for simplicity); this circuit uses wires labeled with indices 0--7, one for each intermediate step in the computation; the process of populating the wires with their values is what is known as \emph{witness generation}.
Since this circuit takes only \texttt{x} and \texttt{y} as inputs, they alone should be enough to compute values for every wire inside the circuit. However, the local variables \texttt{sum} and \texttt{overflow} are not the result of some prior computation and thus the witness generator, which always works from the roots of the AST towards more complex expressions, cannot determine the value they should take.
We solve this by introducing \emph{hints} to the witness generator, which are Haskell functions that describe how to obtain the value for newly defined variables from previously computed values, and are given by the programmer as part of the \plink{} program (see lines 6--7 in \cref{fig:ex-plink}).
\Cref{fig:wg-example} shows an example of the process of witness generation for the circuit shown in \cref{fig:addMod32} starting with the valuation \(\rho = x \mapsto 20, y \mapsto 16\): in the first place, $\rho$ is extended using the hints to a valuation \(\rho'\) containing the values for the local variables. For example, the value for \texttt{sum} is directly computed by the hint \hask{\x y -> (x + y) `mod` 32} to be equal to 4; without such a hint, computing the value for \texttt{sum} would require a specialized algorithm or solving a \CS.
Secondly, witness generation \textit{per se} uses the extended valuation to populate every wire in the circuit in the form of a wire valuation \(\sigma\).

Generating the witness automatically is particularly useful since, in practice, the prover's secret typically consists only of a small number of values
and the values in most wires can be derived mechanically from those, taking the burden of computing all witnesses off the prover.

\input{addMod32}

\input{witness-gen-def}

The rules for witness generation are given in \cref{fig:witness-gen}. The main function \witnessGen{}
takes a list of labeled programs \(\listof{\labp}\) and a valuation \(\rho\) and creates
a wire valuation \(\sigma\) coherent with \(\listof{\labp}\), if possible.
It does so by iterating an auxiliary function \(\genWitnessName{}\) that takes a single
labeled program \(\labp\) and a valuation \(\sigma\) which it extends
with the information from \(\labp\).
There are some cases where there is no coherent valuation; for instance,
in the rule for the ``\nonZeroA{}'' assertion, when the value of the expression \emph{is}
zero, it is impossible to find a coherent value for the witness \(w\).
In these cases, the witness generator simply fails (with $\bot$).
Witness generation effectively gives
a second kind of semantics of the labeled intermediate representation
than the ``valuation-coherence'' (of~\S~\ref{sec:semantics}).
The main difference is that witness generation \emph{returns} a wire valuation \(\sigma\) while
valuation-coherence \emph{checks} if a wire valuation \(\sigma\)
is coherent with the program.

We note that the witness generation hints are irrelevant for the
creation of \CSs and, as such, they are not checked to be correct;
if they are not, the witness generator will simply fail to produce a witness satisfying all the constraints.
This is consistent with the cryptographic point of view, where the prover input is assumed to include the values for all variables, whether they are inputs to the circuit (either public or private) or locally defined.

We further remark that the witness generator could in principle be extended to find the value of every local variable by itself (without any hints), but this would require solving some subsystem of the system of equations, which is in general a costly operation given that \plonk{} constraints are expressive enough to encode arbitrary NP statements~\cite{plonk}; for this reason, we keep the witness generator straightforward, working at the IR level from simple to complex expressions, rather than at the level of the \CSs.

%% file: addMod32.tex
\begin{figure*}[t]
  \centering
  \begin{subfigure}{0.45\textwidth}
  \centering
  \begin{tikzpicture}[scale=0.68, every node/.style={font=\scriptsize}]
    \draw (-1.5,0.7) -- (-2.25,3.2);
    % \draw (-1.646211,0.83646363) -- (-2.25,3.0);
    \fill[fill=white] (-2.25,3.2) circle (0.25cm) node {$x$};
    \draw[right] (-2.25,2.9) node {\tiny\textcolor{red}{0}};

    \draw (-1.5,0.7) -- (-0.75,3.2);
    % \draw (-1.353789,0.83646363) -- (-0.75,3.2);
    \fill[fill=white] (-0.75,3.2) circle (0.25cm) node {$y$};
    \draw[left] (-0.75,2.9) node {\tiny\textcolor{red}{1}};

    \draw (-0.18123662,8.457709e-2) -- (-1.3187634,0.6154229);
    \filldraw[fill=white] (-1.5,0.7) circle (0.2cm) node {$+$};
    \draw[right] (-1.35,0.3) node {\tiny\textcolor{red}{2}};

    \draw (0.18123662,8.457709e-2) -- (1.3187634,0.6154229);
    \draw (1.5,0.7) circle (0.2cm) node {$+$};
    \draw[left] (1.35,0.3) node {\tiny\textcolor{red}{7}};
    \draw (1.353789,0.83646363) -- (0.8962111,1.2635363);
    \draw (0.75,1.4) circle (0.2cm) node {$\times$};
    \draw (0.85,1.0) node {\tiny\textcolor{red}{5}};
    \draw (0.6555557,1.576296) -- (0.4694443,1.9237039);
    \draw (0.0,2.1) node {\(overflow\)};
    \draw (0.4,1.7) node {\tiny\textcolor{red}{3}};
    \draw (0.8444443,1.576296) -- (1.0305557,1.9237039);
    \draw (1.125,2.1) node {32};
    \draw (1.125,1.7) node {\tiny\textcolor{red}{4}};
    \draw (1.646211,0.83646363) -- (2.1037889,1.2635363);
    \draw (2.25,1.4) node {$sum$};
    \draw (2.20,1.0) node {\tiny\textcolor{red}{6}};
    \filldraw[fill=white] (0.0,0.0) circle (0.25cm) node {$\overset{!}{=}$};

    \draw (2.1037889,1.2635363) .. controls +(down:1cm) and +(up:1cm) .. (0.75,-1.5);
    \draw (0.2,0.9) ellipse (2.7cm and 1.8cm);
  \end{tikzpicture}
  \caption{\small Partial arithmetic circuit }\label{fig:addMod32}
  \end{subfigure}\hfill
  \begin{subfigure}{0.525\textwidth}
    \[
    \begin{array}{lcl}
      \rho  &=& x \mapsto 20, y \mapsto 16 \ \, \quad \text{\textcolor{gray}{(user input)}} \\
      \rho' &=& x \mapsto 20, y \mapsto 16,  \quad \text{\textcolor{gray}{(after applying hints)}}\\
         & & sum \mapsto 4,       \\
         & & overflow \mapsto 1   \\
      \sigma  &=& 0 \mapsto 20, 1 \mapsto 16, \quad \text{\textcolor{gray}{(witness generation)}} \\
         & & 2 \mapsto 36, 3 \mapsto \ 1, \\
         & & 4 \mapsto 32, 5 \mapsto 32, \\
         & & 6 \mapsto \ 4,\ 7 \mapsto 36 \\
    \end{array}
    \]
    \caption{\small Witness generation  with user inputs}\label{fig:wg-example}
  \end{subfigure}
  \caption{\small Witness generation for \hask{addMod32} from an example input valuation}
\end{figure*}

%% file: witness-gen-def.tex
\newcommand\witnessGenHelper

\begin{figure*}[t]             % make it float
  \fbox{
    \(\witnessGen :: (\rho, \star{\labp}) \rightarrow \sigma\);\quad
    \(\witnessGen_\rho^* :: (\sigma, \star{\labp}) \rightarrow \sigma\);\quad
    \(\genWitnessName{\rho} :: (\sigma,\labp) \rightarrow \sigma\)}
\[\begin{array}{llcl}
\multicolumn{4}{l}{
\witnessGen(\rho, \listof{\labp}) \eqdef \genWitnessStar{\rho}{\0}{\listof{\labp}} \awhere
}
\\
  \quad & \genWitnessStar{\rho}{\sigma}{\epsilon} &\eqdef& \sigma \\
  \quad & \genWitnessStar{\rho}{\sigma}{(\labp :: \listof{\labp})} &\eqdef&
          \genWitnessStar{\rho}{(\genWitness{\rho}{\sigma}{\labp})}{\listof{\labp}}
\\[3pt]
  \quad & \genWitness{\rho}{\sigma}{(\wire{j})} &\eqdef& \sigma \\
    % constant
  & \genWitness{\rho}{\sigma}{(\cc,j)} &\eqdef& \sigma, \map{j}{\cc}\\
    % boolean constant
  & \genWitness{\rho}{\sigma}{(\bb,j)} &\eqdef& \sigma, \map{j}{\ite{\bb}{1}{0}}\\
    % variable
  & \genWitness{\rho}{\sigma}{(\var,j)} &\eqdef& \sigma, \map{j}{\rho(\var)}
\\
    % arithmetic binop
  & \genWitness{\rho}{\sigma}{(\labe_1 \mops \labe_2,j)} &\eqdef&
    \sigma_2, \map{j}{\val[\sigma_1](\labe_1) \mops_{\F} \val[\sigma_2](\labe_2)}
     \\
    \quad &
    \multicolumn{3}{l}{
    \quad {\color{gray}
    \awhere \mops \in \{+, -, \ast\}
    \wand
    \sigma_1 \eqdef \genWitness{\rho}{\sigma}{\labe_1}  \wand
    \sigma_2 \eqdef \genWitness{\rho}{\sigma_1}{\labe_2}
    }}
\\
    % boolean binop
  & \genWitness{\rho}{\sigma}{(\labe_1 \mops \labe_2,j)} &\eqdef&
    \sigma_2, \map{j}{\wbool{\val[\sigma_1](\labe_1)} \mops_{\F} \wbool{\val[\sigma_2](\labe_2)}}
    \\
    \quad &
    \multicolumn{3}{l}{
    \quad{\color{gray}
    \awhere \mops \in \{\land, \lor, \lxor\} \wand
     \sigma_1 \eqdef \genWitness{\rho}{\sigma}{\labe_1}  \wand
    \sigma_2 \eqdef \genWitness{\rho}{\sigma_1}{\labe_2}
    }}
\\
    % division
  & \genWitness{\rho}{\sigma}{(\labe_1 / \labe_2,w,j)}&\eqdef&
    \sigma_2, \map{j}{\wdiv{\val[\sigma_1](\labe_1)}{\val[\sigma_2](\labe_2)}}, \map{w}{\wdiv{1}{\val[\sigma_2](\labe_2)}}  \\
    \quad &
    \multicolumn{3}{l}{
    \quad{\color{gray}
    \awhere     \sigma_1 \eqdef \genWitness{\rho}{\sigma}{\labe_1}
    \wand
    \sigma_2 \eqdef \genWitness{\rho}{\sigma_1}{\labe_2}
    }}
    \\
    % isZero
  & \genWitness{\rho}{\sigma}{(\isZero{\labe},w,j)}&\eqdef&
    \sigma', \map{j}{\ite{\val[\sigma'](\labe) = 0}{1}{0}}, \map{w}{\wdiv{1}{\val[\sigma'](\labe)}}  \\
    \quad &
    \multicolumn{3}{l}{
    \quad{\color{gray}
     \awhere
     \sigma' \eqdef \genWitness{\rho}{\sigma}{\labe}
     %\wand \cc \eqdef
     %\val[\sigma'](\labe)
     %\wand
    %\cc_j \eqdef \ite{\val[\sigma'](\labe) = 0}{1}{0}
    }}
    \\
    % cast
  & \genWitness{\rho}{\sigma}{\boolToF{\labe}}&\eqdef&
    \genWitness{\rho}{\sigma}{\labe} \\
    % nil
  & \genWitness{\rho}{\sigma}{\nil}&\eqdef& \sigma \\
    % cons
  & \genWitness{\rho}{\sigma}{\labe_1 :: \labe_2}&\eqdef&
      \genWitness{\rho}{\genWitness{\rho}{\sigma}{\labe_1}}{\labe_2}
    \\[3pt]
    % non-zero assertion
  & \genWitness{\rho}{\sigma}{(\nonZeroA{\labe},w)}&\eqdef&
    \sigma', \map{w}{\wdiv{1}{\val[\sigma'](\labe)}}
    {\color{gray} \awhere \sigma' \eqdef \genWitness{\rho}{\sigma}{\labe}}
    \\
    % boolean assertion
  & \genWitness{\rho}{\sigma}{(\booleanA{\labe})}&\eqdef&
    \genWitness{\rho}{\sigma}{\labe}
    \\
    % equality assertion
  & \genWitness{\rho}{\sigma}{(\eqlA{\labe_1}{\labe_2})}&\eqdef&
    \genWitness{\rho}{\genWitness{\rho}{\sigma}{\labe_1}}{\labe_2}
  \\[3pt]
  & \wdiv{\xx}{\yy}&\eqdef&
    \ite{\yy \neq 0}{\xx /_{\F} \yy}{\bot} \\
  & \wbool{\xx}&\eqdef&
    \ite{\xx \in \{0,1\}}{\xx}{\bot}
\end{array}\]
  \caption{\small Witness Generation % for the \plinkIR{} Language
  ($\bot$ means the witness generator globally aborts).}\label{fig:witness-gen}
\end{figure*}

%% file: security.tex
\section{Security Guarantees (Theorems)}\label{sec:security}
Here, we present the security properties that are guaranteed by
\plink{}.
In \S~\ref{sec:correct-labeling} and \S~\ref{sec:correct-compiler}
we present the security results about the \plink{} compiler that have been
mechanized in Liquid Haskell;
together, they guarantee that the compiler preserves the semantics between
the high-level program and the \CS.
In \S~\ref{sec:formal}, we give some examples of how developers can leverage
Liquid Haskell's refinement type system to formally specify and verify
properties of \plink{} programs.

\subsection{Semantic Preservation of Labeling (\plink{} \(\to\) \plinkIR{})}\label{sec:correct-labeling}
\Cref{thm:correct-labeling} formalizes the idea that labeling
(the translation from \plink{} to \plinkIR{}, \(\labeling{\Lambda}{\ee}{\labe}{\Lambda'}\)) is done correctly, in the sense that both \(\ee\) and \(\labe\) model the same computation.
More precisely, this means that \(\sem{\rho}{\ee}{\uu}\) if and only if \(\holds[\sigma]{\labe} \wedge \val(\labe) = \uu\), under the assumption that valuations \(\rho\) and \(\sigma\) agree with each other.
Formally, this notion of ``agreement'' between a name valuation \(\rho\) (mapping \emph{variable names} to values) and a wire valuation \(\sigma\) (mapping \emph{wire indices} to values) is mediated by the labeling environment \(\Lambda\), that keeps track of the index assigned to each variable. For simplicity, we define
\(\agree{\Lambda}{\rho}{\sigma} \eqdef \restr{\rho}{\dom(\Lambda)} = \restr{\sigma \circ \Lambda}{\dom(\Lambda)}\).
Note that, in particular, \(\agree{\0}{\rho}{\sigma}\) always holds.

The theorem is proven by combining several lemmas together:
\begin{lemma}[Witness Generation Completeness]
  Let \(\rho\), \(\sigma_0\), and \(\Lambda_0\) be such that \(\agree{\Lambda_0}{\rho}{\sigma_0}\), let \(\ee\) be a well-typed expression and assume \(\labeling{\Lambda_0}{\ee}{\labe}{\Lambda}\).
  If \(\sem{\rho}{\ee}{\uu}\), then \(\genWitness{\rho}{\sigma_0}{\labe} = \sigma \neq \bot\) and, furthermore, \(\val(\labe) = \uu\).
\end{lemma}
  Intuitively, if \(\ee\) evaluates to some value \(\uu\), then witness generation succeeds and the returned valuation also yields the same output value \(\uu\).

\begin{lemma}[Witness Generation Soundness]
  Let \(\rho\) and \(\sigma_0\) be  valuations and \(\labe\) a well-typed labeled expression.
  If \(\genWitness{\rho}{\sigma_0}{\labe} = \sigma \neq \bot\), then
  \(\holds[\sigma]{\labe}\).
\end{lemma}
Intuitively, whenever witness generation succeeds, the produced valuation is coherent with its input \(\labe\).

\begin{lemma}[Witness Generation Agreement]
  Let \(\rho\), \(\sigma_0\), and \(\Lambda_0\) be such that \(\agree{\Lambda_0}{\rho}{\sigma_0}\) and \(\ee\) a well-typed expression.
  Assume \(\labeling{\Lambda_0}{\ee}{\labe}{\Lambda}\) and \(\genWitness{\rho}{\sigma_0}{\labe} = \sigma \neq \bot\). Then, \(\agree{\Lambda}{\rho}{\sigma}\); that is, agreement is preserved.
\end{lemma}

\begin{lemma}[Essential Uniqueness of Solutions]
  Let \(\rho\) be an arbitrary valuation, \(\Lambda_0\) a labeling environment and \(\ee\) a well-typed and well-formed expression.
  Assume \(\labeling{\Lambda_0}{\ee}{\labe}{\Lambda}\). Then, if there exists a valuation \(\sigma\) such that
  \(\agree{\Lambda}{\rho}{\sigma}\), \(\holds[\sigma]{\labe}\) and \(\val(\labe) = \uu\),
  we also have \(\sem{\rho}{\ee}{\uu}\).
\end{lemma}

The determinism of the \plink{} semantics (appendix \ref{app:semantics}) implies that any valuation \(\sigma\) satisfying the circuit is ``essentially unique'': there may be multiple admissible values for the internal witness wires, but the \emph{output wires}, holding the output value of the entire computation (and the value of each intermediate computation) have exactly one possible value satisfying the circuit.

The above lemmas can be used to prove similar statements about assertions; combining all of them together, we get the semantics preservation of labeling:

\begin{theorem}\label{thm:correct-labeling}
  Let \(\rho\) be an arbitrary name valuation, let \(\ee\) be a well-typed and well-formed expression and let \(\listof{\ass}\) be a list of well-typed assertions.
  Assume that \(\labeling{\0}{\pr{e}{\listof{\ass}}}{\listof{\laba} + \labe}{\Lambda}\).
  Then, we have
  \(\sem{\rho}{\ee}{\uu} \wedge \holds[\rho]{\listof{\laba}} \iff \exists \sigma .\ \agree{\Lambda}{\rho}{\sigma} \wedge \holds[\sigma]{\listof{\laba} + \labe} \wedge \val(\labe) = \uu\).
\end{theorem}

%\subsection{Evaluation Preserves Types}\label{sec:type-preservation}
%Intuitively, \cref{thm:type-preservation} states that evaluation as defined
%in \cref{fig:semantics} preserves the types of expressions:
%\begin{theorem}[Type Preservation]\label{thm:type-preservation}
%  Let \(e\) be a \plink{} expression and \(\rho\) a valuation.
%  If \(e : \tau\) and \(\sem{\rho}{e}{\uu}\), then also \(\uu : \tau\).
%\end{theorem}
%The proof is done by simple induction on the expression \(e\). Type preservation
%is a common desirable property of compilers, and in the case of \plink{} it
%helps in defining the evaluation function, since it implies that some
%cases are impossible in recursive calls.

\subsection{Semantic Preservation of Compilation (\plinkIR{} \(\to\) \plonk{} CS)}\label{sec:correct-compiler}
Intuitively, \cref{thm:correct-compiler} states that
compilation from \plinkIR{} to \plonk{}
\CSs is correct, meaning that
every well-formed labeled program introduces the same constraints as its compilation.
% The proof is done by straightforward induction on \(\labp\).
\begin{theorem}\label{thm:correct-compiler}
  For each well-typed and well-formed labeled program \(\labp\) and wire valuation \(\sigma\), we have
  \(\holds[\sigma]{\labp} \iff \holds[\sigma]{\C(\labp)}\).
\end{theorem}
\begin{remark}\label{rem:wwf}
  The well-formedness assumption is needed for the boolean operators to be equivalent to their constraint-based counterparts.
  Consider, for instance, the expression \(\labe \eqdef (\labe_1 \wedge \labe_2, j)\);
  \(\holds[\sigma]{\labe}\) implies that \(\sigma(j) = (\ite{\val(\labe_1) = 1 \wedge \val(\labe_2) = 1}{1}{0})\),
  and the low-level constraint it introduces is \(\sigma(j) = \val(\labe_1) \cdot \val(\labe_2)\).
  These two expressions are equivalent only under the assumption that \(\val(\labe_1), \val(\labe_2) \in \{0,1\}\). There are two options to guarantee this property:
  \begin{enumerate}[wide,nosep]
  \item Add the ``booleanity'' constraints explicitly for all arguments in the compilation of each boolean operation. While this solves the problem, it introduces three constraints where one could be enough (see the compilation rules in \cref{fig:compilation}).
  \item Prove that every labeled expression \(\labe : \tbool\), if \(\holds[\sigma]{\labe}\), then \(\val(\labe) \in \{0,1\}\).
  %; with this, typing rules are enough to prove the required guarantees.
    This property is straightforward to prove in all cases except for \(\labe = \wire{j}\), since then \(\val(\labe) = \sigma(j)\) \emph{but knowing \(\holds[\sigma]{\labe}\) gives no information about the value of \(\sigma(j)\)} (see \cref{fig:semantics-ir}).
    The only way to ensure that \(\sigma(j) \in \{0,1\}\) is if \(j\) is a reference to a non-pointer expression that does enforce \(\sigma(j) \in \{0,1\}\) either directly
    (\eg{} a boolean-declared variable)
    or indirectly
    (\eg{} if \(\holds[\sigma]{(\labe_1 \wedge \labe_2, j)}\) and \(\val(\labe_1), \val(\labe_2) \in \{0,1\}\), then also \(\sigma(j) \in \{0,1\}\) without a need for an explicit ``booleanity'' constraint).
    This is exactly what wire well-formedness (\cref{fig:wwf}) is defined to solve.
  \end{enumerate}
\end{remark}

\subsection{Formal Specification \& Verification}\label{sec:formal}
\plink{} is implemented as an embedded DSL in (Liquid) Haskell; as such,
programs written in \plink{} are just Haskell values and therefore can be
verified using Liquid Haskell.
The exact properties that are specified and proven about \plink{} programs
are application-dependent and can be defined by the user as needed,
making this approach applicable for a broad variety of verification properties.
We present below five types of properties that we proved in our development.
% We outline below a series of examples of properties that a user might wish to state and prove about their \plink{} programs that can be verified through Liquid Haskell's refinement type system:
%
\begin{enumerate}[wide,nosep]
\item \textbf{Types of expressions}: \plink{}'s compilation function has the precondition that the expressions it takes are well-typed.
Therefore, the user is required to prove well-typedness of their programs by writing refinement type specifications. %  that are then checked by Liquid Haskell.
For instance, the following type annotation says that the ``equality checking'' operator takes two field elements and returns a single boolean element:
\hask{{-@ (=?) :: FieldDSL p -> FieldDSL p -> BoolDSL p @-}}.
\item \textbf{Values of expressions}: for instance, we prove %, using deep verification,
that under any valuation \(\rho\), any expression of type \texttt{TBool} can only take values in \(\{0,1\}\):
  \begin{minted}[frame=single]{haskell}
{-@ booleanity :: ρ:NameValuation p -> e:BoolDSL p
             -> {v:DSLValue p | eval e ρ = Just v} -> {v = VF 0 || v = VF 1} @-}
  \end{minted}
Theorems \ref{thm:correct-labeling} and \ref{thm:correct-compiler}
  propagate this property to the constraints:
  the variable corresponding to a boolean expression in the CS
  can only take the values in \(\{0,1\}\).

\item \textbf{Full functional correctness}, by writing arbitrary theorems about functions and proving them externally.
For instance, we proved that the result of ``\texttt{rotateR}'' (as presented in \cref{fig:rotateR}) is a permutation of its input and how exactly the elements are swapped around:
  \begin{minted}[frame=single]{haskell}
{-@ rotateSpec :: τ:Ty -> v:VecDSL p τ -> n:Btwn 0 (vlen v) -> i:Btwn 0 (vlen v)
               -> { get τ (rotateR τ v n) i =
                    get τ v ((i + vlen v - n) mod (vlen v)) } @-}
  \end{minted}
This property also propagates to the \CS:
for example, if \texttt{vec} is a vector of length 3,
\hask{get TF (rotateR TF vec 1) 2} and
\hask{get TF vec 1}
will have the same wire in the \CS.

%if $x_1$, $x_2$, $x_3$ are variables in the \CS,
%then $[x_2,x_3,x_1]$ are the output variables of \hask{rotateR t [x1,x2,x3] 1}.
%
%(the \(i^{th}\) variable  of \hask{rotate t vec j} in the \CS
%is going to be the ((i+j) `mod` vlen v) of the \hask{vec}).

\item \textbf{Domain-specific pre- and post-conditions}: for instance, the main compression loop of the SHA-256 algorithm processes its input in \textit{blocks} of length 512; thus, the algorithm defines a \emph{preprocessing} phase that pads the input with additional bits to ensure the resulting length is a multiple of 512. Part of this padding is the length of the input message encoded as a 64-bit integer, so the input must be a bitstring of less than \(2^{64}\) bits. Both of these properties (the \emph{precondition} that the message is not too long and the \emph{postcondition} that the resulting length is a multiple of 512) can be written as the below specification:
\begin{minted}[frame=single]{haskell}
{-@ padding :: msg:{VecDSL p TBool | vlen msg < pow 2 64}
            -> {res:VecDSL p TBool | (vlen res) mod 512 = 0} @-}
\end{minted}
\item \textbf{Consistency of internal data}: for instance, in the reference implementation of the Poseidon2 hash function~\cite{poseidon2impl}, the parameter \texttt{d} admits only values in \(\{3,5,7\}\), but the data validator mistakenly accepts \(\texttt{d}=11\) too, allowing for an invalid internal state.
The \plink{} implementation defines a type that enforces consistency automatically as \hask{{-@ type ValidD = {d:Int | d = 3 || d = 5 || d = 7} @-}}.
\end{enumerate}

%% file: implementation.tex
\section{Implementation}\label{sec:implementation}
In this section, we present the implementation of the
\plink{} compiler~\cite{plink-impl} and
how it is different from the theoretical model described in this paper.

The \plink{} language has been implemented as an
\emph{embedded}~\cite{embedding} Domain Specific Language (eDSL) in Liquid Haskell
%(\ie{} \plink{} programs are just Haskell expressions)
and the compiler is implemented in $\sim$1.5K Lines of Code (LoC) plus Liquid Haskell annotations.
These annotations perform \emph{light} verification~\cite{tpfa} of the \plink{} compiler.
For example, the labeling function has an additional argument \(m\)
representing an upper bound on the labels that have been assigned so far
%(that is, the next available label),
and returns an updated bound \(m'\),
so that the resulting \plinkIR{} program can be proven
to use as wire indices only integers between \(m\) and \(m'-1\);
this simple ``light verification'' property directly implies that wire indices
are never shared between different subexpressions.

Aside from these  verification properties, the lemmata and theorems
stated in this paper have been mechanized using
\emph{deep} verification, that is, they have been stated and proven
as independent functions. All the proofs together take up $\sim$4.5K LoC and verification takes $\sim$50 minutes.

%These deep proofs do not rely on the theory of finite fields,
%since Liquid Haskell (via CVC5's theory~\cite{finitefieldssmt}) requires fixing a concrete field in advance,
%but the implementation is polymorphic on the finite field.
%Thus, \plink{}'s finite field elements are represented logically as floating point numbers.
%Yet, this representation does not affect the proofs of correctness of the compiler,
%since the theorems state semantic preservation, and this is independent of the arithmetic operations that are being used as long as some elementary properties are met
%(e.g. the proofs require \(\forall x,y .\ y \neq 0 \Rightarrow (x/y) \cdot y = x\), and this holds for both numeric datatypes).

\subsection{Standard library}\label{sec:stdlib}
\plink{} comes with a standard library written in Haskell and verified using Liquid Haskell
that implements functions commonly used in the development of cryptographic programs, %  as arithmetic circuits,
such as addition modulo powers of 2, component-wise operations on vectors
and logical shifts and rotations on bitstrings.
This library takes $\sim$300 LoC
and verifies in $\sim$15 seconds.

As an example, \cref{fig:rotateR} shows the library implementation of
the \texttt{rotateR} function (that shifts the input vector to the right, wrapping around so that the removed elements are appended at the left).
\begin{figure}[t]
  \centering
\begin{minted}{haskell}
{-@ rotateR :: τ:Ty -> u:VecDSL p τ -> Btwn 0 (vlen u)
            -> {v:VecDSL p τ | vlen v = vlen u} @-}
rotateR :: Ty -> DSL p -> Int -> DSL p
rotateR τ xs n = let (ys, zs) = vTakeDrop τ (vlen xs - n) xs in vAppend τ zs ys
\end{minted}
  \caption{\small \plink{} implementation of \texttt{rotateR}}\label{fig:rotateR}
\end{figure}

Notice how the \emph{logic} of these functions matches exactly
that of a Haskell implementation---recursion, pattern matching, etc.---%
so that the only difference is
the Liquid Haskell annotations and the additional ``type'' parameter.
Liquid Haskell annotations are used to formally specify properties
of the implementation to be checked statically. For instance,
\texttt{rotateR} \textbf{requires} that its integer argument is
a natural number less than the length of the vector and \textbf{ensures}
that its output is the same length as its input.
The type parameter \texttt{τ} is used to implement (explicit) parametric polymorphism in \plink{}:
the type system is implemented as Liquid Haskell refinements,
and these require that values that appear in specifications are explicitly defined beforehand.

As a final remark, the top-level programs \(p\) described in \cref{fig:plink-syntax}
are implemented as a monad called \texttt{PlinkST} (cf. \cref{fig:ex-plink})
that wraps any value (most often, a \plink{} expression \(e\)) and
carries additional information about the program;
this consists mainly of the list of assertions \(\star{a}\)
that have been placed so far, but it also includes the hints to the witness generator
as described in \S~\ref{sec:plink-example} and \S~\ref{sec:witness-gen}.

\subsection{Optimizations}\label{sec:optimizations}
In the \plonk{} zkSNARK,
\emph{proving time} and \emph{circuit preprocessing time}
grow with the number of arithmetic gates in the circuit~\cite{plonk};
for this reason, there is a practical interest in minimizing the size of circuits,
either by an optimization pass in the compiler~\cite{clap}
or by simplifying the final \CSs
themselves~\cite{plonk-optimizations,distilling-constraints}.

\plink{} implements two optimization strategies to minimize the number of constraints generated:
%transform high-level programs to more efficient ones
%(introducing fewer constraints):
\emph{inlining} and \emph{common subexpression elimination}.

\paragraph{Inlining}\label{sec:inlining}
\plonk{}-style constraints allow to encode simultaneously
addition, multiplication of expressions by constants and
multiplication of two expressions.
However, our direct compilation approach (per \S~\ref{sec:translations}) does not
take full advantage of it, producing more equations than needed.
For example, the expression \(2 \ast x + y\) would produce a system of three constraints,
when it can be encoded with a single (linear combination) constraint as
$2 \cdot x_1 + 1 \cdot x_3 -1 \cdot x_4 + 0 \cdot (x_1 \cdot x_3) + 0 = 0$.

Automatically performing such optimizations  requires special treatment of
certain expressions, like linear combinations.
\plink{} thus makes a pass coalescing
specific combinations of basic arithmetic operations into more specialized ones,
which are implemented with ad-hoc terms in the syntax.
Inlining  happens in the first phase of the compiler, before labeling,
so that the compiler
handles simpler expressions and avoids creating unnecessary  labels.
In parallel, the compiler runs \emph{constant folding}, since both optimizations can benefit from each other.

Further, we prove the following result about soundness of optimizations:
\begin{theorem}[Optimization Soundness]
  Let \(e\) be a \plink{} expression and \(\rho\) a valuation. Then,
  for any value \(\uu\),
  \(\sem{\rho}{\ee}{\uu} \iff \sem{\rho}{opt(\ee)}{\uu}\),
  where \(opt\) is the inlining optimization.
  Therefore, for any assertion \(a\),
  \(\holds[\rho]{\ass} \iff \holds[\rho]{opt(\ass)}\).
\end{theorem}

The theorem above rules out more optimizations as unsound than one may anticipate at first. Notably, optimizing away multiplications by 0 is unsound: consider a candidate redex like \((x/y) \cdot 0\), for instance, which would naively be optimized away to simply \(0\). However, this yields a reduct with strictly more solutions than the original expression, as the compilation of \((x/y) \cdot 0\) includes a constraint forcing \(y \neq 0\), while the compilation of the constant \(0\) does not.
Note that these redexes may arise from the application of constant folding, even if not present in the source program; for example, \((1-1) \ast x\) would reduce to \(0 \ast x\).

\paragraph{Common Subexpression Elimination (CSE)}\label{sec:cse}
CSE~\cite{cse} is a standard compiler optimization
that reduces unnecessary re-computation of available data. In
arithmetic circuits, it can be implemented by sharing a single output wire
among equal subexpressions, so that the constraints are added
only once. This sharing is possible through the use of pointers, which are created during labeling.

In  \plink{}, CSE is implemented
by extending the labeling environment \(\Lambda\) to include
all subexpressions, instead of only variables.
Because
CSE significantly complicates the labeling process
as well as the proof of \cref{thm:correct-labeling}, it has not
been included in the theoretical model and is only partially verified
in the theorem about semantic preservation of labeling
(concretely, the case for variables \emph{is} mechanized, since each variable is assigned a single wire even without CSE).
Still, an interesting line of future work is to extend that theorem to fully support CSE,
by carrying a stronger invariant about the set of previously used wires \(\W\) (the only ones allowed for pointers in a well-formed expression; see \cref{fig:wwf}).

%% file: benchmarks.tex
\section{Benchmarks}\label{sec:benchmarks}
To evaluate the expressiveness of the \plink{} language, we use it to implement
and partially verify two popular hash functions in the area of ZK proof systems,
SHA-256 and Poseidon2.
These benchmarks are especially relevant because hash functions are used very frequently
in zkSNARKs, as they are an important part of many popular applications,
such as rollups %(where they are used for verifying Merkle trees)
or signatures validity; further
%(where they are used to hash messages); further,
these two hash functions were defined
with different goals:
%and following different strategies,
%so they offer good opportunities to benchmark the \plink{} compiler:
Poseidon2 was designed with the explicit goal of being \emph{arithmetization-friendly}
(based solely on arithmetic operations over the native finite field),
while SHA-256 was designed to be efficiently computable on 32-bit processors,
so it poses problems for % finite field
arithmetization.

Regarding formal verification, hash functions present a challenge: by design,
there is no simple relation between their inputs and outputs,
so formally specifying their behavior means
re-implementing the function in the specification language.
Still, it is possible to formally verify their basic building blocks,
which are combined in a functional way helping reduce the chance of errors.

Concretely, in our implementation both hash functions are written using functions from our formally verified standard library.
%As mentioned in \S~\ref{sec:stdlib}, the standard library contains
%formal specifications that are enforced by the compiler.
This alone increases
the security guarantees of the programs implemented using it, and also provides useful postconditions for formal verification.
As an additional safeguard, the witness generator can help in debugging an incorrect implementation:
since the whole list of witnesses (including the ``output'' values of the circuit)
is available to the developer, it can be checked against the expected result of the
hash function. %, which can be obtained from a standard implementation.

\subsection{SHA-256}
Our implementation of SHA-256 in \plink{} consists of $\sim$250 LoC (160 for the logic and 90 for the definition
of numeric constants) using several library functions
from \S~\ref{sec:implementation} since the SHA-256 algorithm is
heavily based on 32-bit arithmetic.
By using these functions as building blocks, it can be written
in a completely functional way,
thus mirroring an implementation one would write in Haskell.

%\begin{figure}[ht]
%  \centering
%  \begin{minted}[frame=single]{pascal}
%    S1 := (e rightrotate 6) xor (e rightrotate 11) xor (e rightrotate 25)
%    ch := (e and f) xor ((not e) and g)
%    temp1 := h + S1 + ch + k[i] + w[i]
%  \end{minted}
%  \caption{Fraction of the SHA256 compression function (pseudo-code)}\label{fig:sha-pseudo}
%\end{figure}

%\begin{figure}[ht]
%  \centering
%  \begin{minted}[frame=single]{haskell}
%    -- convert needed numbers to bit-vectors
%    e' <- toBinary 32 e
%    f' <- toBinary 32 f
%    g' <- toBinary 32 g
%
%    -- operate on them
%    let s1' = (rotate e' 6) `vXor` (rotate e' 11) `vXor` (rotate e' 25)
%    let ch' = (e' `vAnd` f') `vXor` ((vNot e') `vAnd` g')
%
%    -- convert back to field values
%    s1 <- fromBinary s1'
%    ch <- fromBinary ch'
%
%    -- first temp value
%    temp1 <- pure h >>= plus s1 >>= plus ch >>= plus (k!!i) >>= plus wi
%  \end{minted}
%  \caption{Fraction of the SHA256 compression function (PLINK)}\label{fig:sha-plink}
%\end{figure}

Even if, as discussed above, the input-output specification of SHA-256 is impractical,
there are interesting correctness properties that can be specified and verified in \plink{}.
%there are some interesting pre- and post-conditions for some of the components that
%can be stated and proven in \plink{}.
To give a concrete example, SHA-256 works by splitting its input message into chunks
of 512 bits, or 16 32-bit words; then, each chunk is extended to a list of 64 words
which is compressed by using each of the words to sequentially update a list of 8 variables.
It is challenging to keep track of these various lengths and to ensure
that each of the components returns a list of the size that the next one expects,
but refinement types
can encode such requirements.
% offer a powerful framework to address this kind of situations,
%by having
%the compiler can verify that the implementation indeed satisfies these requirements.
%
For example, the refinement type signatures for \texttt{extend} and \texttt{vChunk}
could be:
\begin{minted}[frame=single]{haskell}
  {-@ extend :: ListN (Word p) 16 -> PlinkST p (ListN (Word p) 64) @-}
  {-@ vChunk :: τ:Ty -> n:Nat1 -> v:{VecDSL p τ | (vlen v) mod n = 0}
             -> {l:[{w:VecDSL p τ | vlen w = n}] | n * len l = vlen v} @-}
\end{minted}
These refinements express---along with the \plink{} type signatures---%
the length requirements of these functions.
% Since they are implemented by relying on verified library functions, these
% properties can be proven directly from the postconditions of those.
Verification of the whole SHA-256 implementation takes around 20 seconds.

Finally, we evaluate the effectiveness of the \plink{} compiler optimizations%
---inlining and CSE---on our SHA-256 implementation.
The length of the input message has an impact on the size of the
final \CS: the more 512-bit blocks there are in the message,
the more constraints there are in the system, which means a longer running
time for the prover. We present in \cref{fig:benchmarks}(a)
the number of constraints for inputs of 1--7 blocks and all four combinations of
the two optimization strategies.
We can draw three conclusions from this graph:

\begin{figure}[t]
  \begin{center}
  \input{graphs}
  \end{center}
  \caption{\small Size of the constraint systems generated by \plink{}
  (lower is better)}%
  \label{fig:benchmarks}
\end{figure}
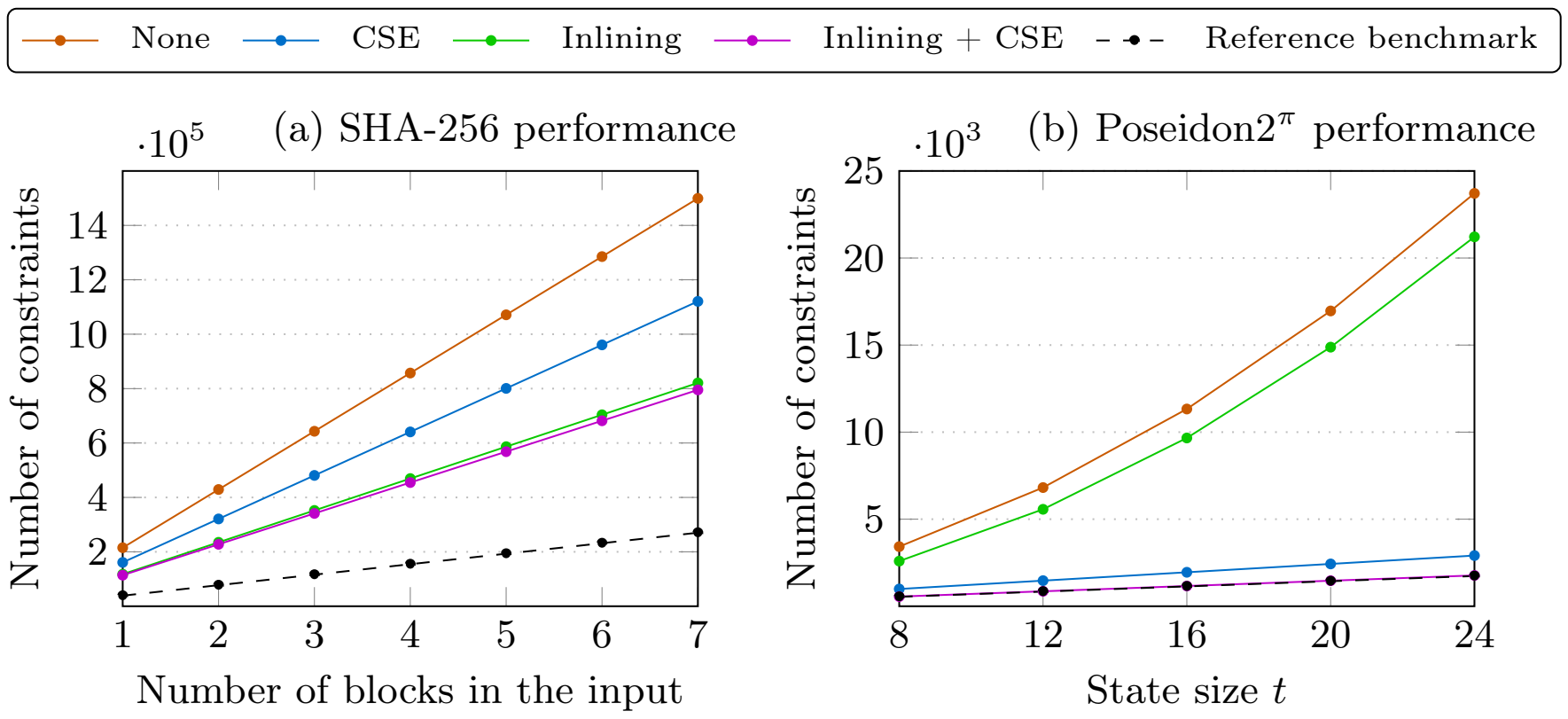

\begin{enumerate}[leftmargin=*,wide,nosep]
\item The inlining optimization is very efficient in reducing the number of constraints:
  just on its own, it reduces the number of constraints by around 45\%.
\item CSE is efficient on its own (around 25\% reduction) but
  it has only a small effect when applied in combination with inlining
  (it shows a 3.1\% improvement with respect to applying only inlining).
\item The number of constraints grows linearly with the number of blocks across
  all combinations.
  While unsurprising for the unoptimized programs, this shows that there is
  only a constant chance of creating redundant
  constraints that can be amortized by sharing wires through CSE.\
\end{enumerate}

Finding existing benchmarks for comparison is challenging because
%there is little published material on the topic and
the industrial applications
use optimized implementations of \plonk{}.
% that support different styles of constraints.
 The benchmark closest to ours~\cite{zk-bench}
produced a system with 38799 constraints for inputs of one block.
This result (linearly extrapolated) is shown
in~\cref{fig:benchmarks}(a); the \plink{} compiler with full
optimizations produces around three times as many constraints for SHA-256,
which we consider acceptable as efficiency was not our main goal.

\subsection{Poseidon2}
Poseidon2~\cite{poseidon2} is a closely related family of hash functions indexed,
among other parameters, by the size \(t\) of its output,
and based on a permutation over \(\F^t\) called \poseidonPi{}
(\ie{} a bijection \(\F^t \to \F^t\)).
In this benchmark we focus on analyzing \poseidonPi{}, % as is commonly done,
since using it to write a complete hash function is mostly language-independent.
Our implementation of the permutation takes  $\sim$170LoC,
plus an additional 970 lines for defining the numeric constants necessary for a collection of particular instances.
The verification time is $\sim$60 seconds.

The \poseidonPi{} permutation consists of a succession of \emph{rounds} that modify the \emph{state} \(\in \F^t\), where in each round
\begin{enumerate*}
\item a number of constants is added to the state,
\item\label{step:sbox} some or all of the coordinates of the state are raised to a fixed exponent \(d\), and
\item\label{step:linear} the state is multiplied by a \(t \times t\) matrix (each round uses the \emph{external} matrix \(M_{\mathcal{E}}\) or the \emph{internal} one \(M_{\mathcal{I}}\)).
\end{enumerate*}

% Put here manually to be at the top of the page
\begin{wraptable}{rt}{4.7cm}
  \small
  \caption{\small Constraint \# for \(M_{\mathcal{E}} \cdot x\)}%
  \label{tab:external-opt}
  \centering
    \begin{tabular}{lrrrrr}
      \toprule
      State size & 4  & 8   & 12  & 16  & 20 \\
      \midrule
      None       & 22 & 164 & 324 & 536 & 800 \\
      CSE        & 8  & 33  & 49  & 65  & 81  \\
      Inlining   & 22 & 148 & 300 & 504 & 760 \\
      Both       & 8  & 28  & 44  & 60  & 76  \\
      \bottomrule
    \end{tabular}
\end{wraptable}
Unlike SHA-256, \poseidonPi{} was designed for use in zkSNARKs, so it
allows for a high degree of optimization that reduces the number of constraints.
For example, in step~(\ref{step:sbox})
above, the authors recommend using a
square-and-multiply scheme to implement exponentiation;
\plink{}'s optimizations can achieve the same number of constraints with little user effort.
Moreover, the authors give concrete suggestions~\cite[App. B]{poseidon2} on how to
compute the product of the state vector with the matrix in step~(\ref{step:linear}).
For instance, they show how their strategy allows for encoding multiplication by their chosen \(4 \times 4\) external matrix in just 8 \plonk{} constraints.
Their technique can be implemented directly in \plink{}, obtaining the same performance after optimizations, as shown in table~\ref{tab:external-opt}. This table also shows the number of constraints for different values of \(t\) and all combinations of optimizations.

Finally, \cref{fig:benchmarks}(b) shows how the number of \plonk{} constraints increases relative to the state size \(t\) in comparison with the optimal value from~\cite[Fig. 3]{poseidon2}. We note that these numbers include only the constraints relative to matrix multiplications for an entire run of the permutation (all internal and external rounds, combined), as the constraints introduced in the exponentiation step are highly dependent on the parameter \(d\).
From this data, we can conclude:
\begin{enumerate}[leftmargin=*,wide,nosep]
\item CSE achieves close to optimal performance when applied to a circuit that
  is designed for constraint efficiency, since
  they both aim at computation reuse.
%  it also aims at the reuse of computations.
  In fact, CSE reduces the growth in constraints from quadratic to only linear.
\item Inlining does not help much by itself, but it does close the gap between
   CSE and the claimed optimal value. We note that
  this behavior is reversed with respect to SHA-256, where
  inlining was the more effective optimization.
\end{enumerate}

%% file: graphs.tex
\definecolor{mycolor1}{HTML}{C95A00}
\definecolor{mycolor2}{HTML}{006FC9}
\definecolor{mycolor3}{HTML}{0BC900}
\definecolor{mycolor4}{HTML}{BE00C9}

\begin{tikzpicture}[scale=0.95]
  \begin{axis}[
    xlabel={Number of blocks in the input},
    ylabel={Number of constraints},
    ylabel near ticks,
    xlabel near ticks,
    xmin=1, xmax=7,
    ymin=0, ymax=1600000,
    xtick={1,2,3,4,5,6,7},
    ytick={200000,400000,600000,800000,1000000,1200000,1400000},
    % legend cell align=left,
    ymajorgrids=true,
    grid style=dotted,
    scaled y ticks=base 10:-5,
    width=0.5\textwidth,
    height=5cm,
    title=(a) SHA-256 performance,
    title style={at={(3.0cm,3.25cm)}},
    ]

    \addplot[color=mycolor1, mark=*, mark size=1pt]
    coordinates {
      (1,215100)(2,429132)(3,643164)(4,857196)(5,1071228)(6,1285260)(7,1499292)
    };
    % \addlegendentry{No optimizations}

    \addplot[color=mycolor2, mark=*, mark size=1pt]
    coordinates {
      (1,161081)(2,320931)(3,480877)(4,640821)(5,800767)(6,960711)(7,1120655)
    };
    % \addlegendentry{CSE}

    \addplot[color=mycolor3, mark=*, mark size=1pt]
    coordinates {
      (1,117724)(2,234924)(3,352124)(4,469324)(5,586524)(6,703724)(7,820924)
    };
    % \addlegendentry{Inlining}

    \addplot[color=mycolor4, mark=*, mark size=1pt]
    coordinates {
      (1,114184)(2,227655)(3,341176)(4,454696)(5,568217)(6,681737)(7,795257)
    };
    % \addlegendentry{Inlining + CSE}

    \addplot[color=black, mark=*, mark size=1pt, dashed]
    coordinates {
      (1,38799)(2,77384)(3,115969)(4,154554)(5,193139)(6,231724)(7,270309)
    };
    % \addlegendentry{Reference benchmark}

  \end{axis}

  \begin{axis}[
    xlabel={State size \(t\)},
    ylabel={Number of constraints},
    ylabel near ticks,
    xlabel near ticks,
    xmin=8, xmax=24,
    ymin=0, ymax=25000,
    xtick={8,12,16,20,24},
    ytick={5000,10000,15000,20000,25000},
    legend style={at={(-0.2,4.7cm)}, anchor=north, legend columns=-1,
      column sep=5pt,
      % cells={anchor=west},
      % matrix anchor=north,
      font=\scriptsize,
      rounded corners=2pt},
    xshift=0.5\textwidth,
    % legend cell align=left,
    ymajorgrids=true,
    grid style=dotted,
    scaled y ticks=base 10:-3,
    width=0.5\textwidth,
    height=5cm,
    title=(b) \(\mathrm{Poseidon2}^\pi\) performance,
    title style={at={(3.0cm,3.25cm)}},
    ]

    \addplot[color=mycolor1, mark=*, mark size=1pt]
    coordinates {
      (8,3424)(12,6816)(16,11328)(20,16960)(24,23712)
    };
    % \addlegendentry{No optimizations}

    \addplot[color=mycolor2, mark=*, mark size=1pt]
    coordinates {
      (8,990)(12,1470)(16,1950)(20,2430)(24,2910)
    };
    % \addlegendentry{CSE}

    \addplot[color=mycolor3, mark=*, mark size=1pt]
    coordinates {
      (8,2592)(12,5568)(16,9664)(20,14880)(24,21216)
    };
    % \addlegendentry{Inlining}

    \addplot[color=mycolor4, mark=*, mark size=1pt]
    coordinates {
      (8,554)(12,858)(16,1162)(20,1466)(24,1770)
    };
    % \addlegendentry{Inlining + CSE}

    \addplot[color=black, mark=*, mark size=1pt, dashed]
    coordinates {
      % (8,554)(12,858)(16,1162)(20,1466)(24,1770)
      (8,542.92)(12,840.84)(16,1138.76)(20,1436.68)(24,1734.6)
    };
    % \addlegendentry{Reference benchmark}

    \legend{None, CSE, Inlining, Inlining + CSE, Reference benchmark}
  \end{axis}
\end{tikzpicture}

%% file: related.tex
\section{Related work}\label{sec:related}
%In this section, we review the previous work most closely related to our approach.

\paragraph{Formal verification in cryptography}
Formal methods have  been applied in cryptography
for mechanizing security proofs.
As notable examples,
the EasyCrypt  framework~\cite{easycrypt}
formally specifies and verifies the security of cryptographic protocols;
Fiat Crypto~\cite{fiatcrypto} provides a technique for
performing cryptographic arithmetic in high-level code with \coq{} machine-checked proofs;
and ProvenZK~\cite{ProvenZK} is a Lean library that mechanizes the cryptographic security of ZK protocols.
Such works aim to mechanize the security of cryptographic protocols,
while \plink{} assumes the soundness of \plonk{} and propagates it
closer to the user.

% SORRY
\paragraph{Formal methods in Zero-Knowledge}
Formal methods have been used in several ways within the scope of ZK.
For example,
\citet{zkPi} show how to construct a ZK proof of knowledge of a Lean proof,
\citet{distilling-constraints} use formal reasoning to
optimize the size of constraint systems, and
\citet{underconstrained-zk,zk-verification} mechanically verify the correctness
of \CSs. Such techniques are complementary to \plink{}.

\paragraph{DSLs for ZK systems}
Due to the increasing popularity of ZK proofs and to the expanding
scope of their applications, numerous DSLs have been developed recently
to help in their construction.
ZoKrates~\cite{zokrates} is a mature DSL, developed in Rust,
that compiles to a Rank-1 Constraint System (R1CS) originally
built to generate Solidity smart contracts.
Circom~\cite{circom} is similarly developed in Rust and emits R1CS,
but it additionally generates witness generator functions in both C\texttt{++} and WebAssembly.
Noir~\cite{noir} is a recent DSL, also developed in Rust,
which compiles to a higher level representation
called Abstract Circuit Intermediate Representation (ACIR), % ~\cite{ACIR},
aimed to target multiple backends.
CirC~\cite{circ} is a DSL implemented in (originally Haskell and then) Rust
that compiles to R1CS, but also SMT (used for verification and bug-finding),
and ILP (used for optimization).
Lurk~\cite{lurk} is a Turing complete, LISP-like programming language
that compiles down to R1CS.
Though carefully designed, none of these DSLs provides a formal correctness
guarantee for the generated \CSs.

\begin{table}[t]
\caption{\small Comparison of \plink{} with other verified DSLs for ZK.
Verification can be that the
\textit{Compiler} is correct,
the \text{\CS}  adheres to a specification,
or \textit{Functional} correctness.
}
\label{tab:related}

\begin{center}
   \small
\begin{tabular}{l@{\quad}l@{\quad}l@{\quad}l@{\quad}l}
\toprule
DSL & Target CS & Written in & Verification & Verified using\\
\midrule
Coda & R1CS & OCaml (eDSL) & Functional & Rocq\\
Leo & R1CS & Rust & Compiler + CS & ACL2\\
Clap & \plonk{} & Rust (eDSL) & Compiler & Agda\\
\textbf{\plink} & \textbf{\plonk} & \textbf{LH (eDSL)} & \textbf{Compiler + Functional} & \textbf{LH}\\
\bottomrule
\end{tabular}
\end{center}
\end{table}

Closely related to \plink{},
three other compilers stand out:
Coda~\cite{coda}, Leo~\cite{leo}, and Clap~\cite{clap},
whose comparison with \plink{} is summarized in~\cref{tab:related}.
In the verification column, we distinguish between
\begin{enumerate*}
\item \textbf{functional} correctness
  (high-level programs, describing arithmetic circuits, are verified);
\item \textbf{compiler} correctness (the translation from high-level programs
  to \CSs is verified \`a la CompCert~\cite{compcert}); and
\item \textbf{\CS} correctness (the CS itself
  is proven to satisfy a given specification).
\end{enumerate*}

Coda~\cite{coda} is a high-level, functional DSL with native support for refinement types.
%that can be used by developers to formally specify and verify their programs.
Coda's type system is highly expressive
(permitting the specification of number-theoretic properties of finite field elements),
which means that verification cannot be done fully automatically;
instead, it generates \coq{} proof obligations to be discharged by the user.
Even though both Coda and \plink{} rely on refinement types,
they differ in three main ways.
First, as the \plink{} language is embedded in Liquid Haskell, refinement types
can be used to prove correctness of the \emph{compiler} itself
as well as about the high-level programs written in \plink{}.
Second, instead of developing a new refinement type system,
we rely on Liquid Haskell's, which is well-established and decidable.
As a result, the verification of \plink{} programs
is done automatically by Liquid Haskell's SMT solver,
without the need for user provided \coq{} proofs.
Lastly, they follow different approaches for verification: to the best of our knowledge, Coda cannot prove theorems about Coda programs externally (as in ``deep verification''), while Plink supports both light and deep verification. On the other hand, Plink only has simple types, so some properties that can be proven in Coda with light verification (via its native refinement types) require deep verification in Plink.

A different approach is that of Leo or Clap:
both are concerned with certifying compiler correctness, which is proven by
modeling the implementation in a proof assistant and proving correctness of the model.
In comparison, \plink{} uses Liquid Haskell both as an implementation language
and a theorem prover, so there is no need to model the implementation externally
and thus the object that is proven secure is the compiler itself, not a model,
minimizing the chance of errors.

To the best of our knowledge, only the Clap compiler has mechanized meta-theory,
but their mechanization approach
differs slightly from ours. While we define an explicit notion of semantics of the  \plink{} language, Clap's semantics is defined exclusively by its witness generator, so its meta-theory (\cite[definitions V.1 and V.2]{clap}) relates the success of witness generation to satisfiability of the \CS.
Moreover, our compiler crucially relies on an intermediate representation as a stepping stone between the high-level language and the target \CSs, and its meta-theory proves semantic preservation of both compiler phases independently.
Clap's meta-theory, on the other hand, connects witness generation in the high-level language directly with the satisfiability of the generated \CSs, which creates an obstacle for defining when two valuations (or \emph{traces}) agree on the inputs and outputs:
\textit{``On the other hand, the proof of soundness becomes significantly more complex when dealing with non-fully-constrained traces. [...] Relaxing soundness to allow for non-fully-constrained traces required the introduction of the \(\clapApprox\) equality introduced previously.''}~\cite[\S~V.C]{clap} (where \(\clapApprox\) is previously defined to be a function that matches two valuations only on the positions of their inputs and outputs, i.e. skipping intermediate variables). In \plink{}'s case, the statement becomes simpler because expressions are explicitly labeled with their output wire.
Additionally, having no ``output'' in the target means that there is no notion of ``value'' to speak of, so an analogue of our \cref{thm:correct-labeling} cannot be expressed in Clap's framework. Conversely, both their theorems V.1 and V.2 are implied by a combination of our theorems \ref{thm:correct-labeling} and \ref{thm:correct-compiler}.
Yet, while our extra  level of semantics makes our meta-theory clearer, it also makes  our proofs longer.

%% file: conclusion.tex
\section{Conclusions}\label{sec:conclusions}

We presented \plink{}, a new formally verified, strongly-typed, and declarative
DSL for describing relations to be proved with the \plonk{} zkSNARK.
\plink{} programs are written and verified in Liquid Haskell, and then
compiled into \plonk{}'s algebraic constraint systems.
We mechanically proved that the soundness of \plonk{} is propagated
to \plink{} programs by this compilation and also that
the verified properties are satisfied by the generated constraints.
Additionally, the \plink{} compiler implements two optimization strategies
for producing smaller constraint systems, one of which is also mechanized.
We implemented and partially verified in \plink{} the Poseidon2 and SHA-256 hash functions,
showing that \plink{} is suitable for encoding commonly used cryptographic functions.

%% file: typing.tex
\section{Typing rules for \plink{}}\label{app:plink-typing}
\Cref{fig:plink-typing} presents the typing rules for the \plink{} language,
which are completely standard:

\begin{figure}[H]

\judgmentheader{Typing}{\type{\ee}{\typ}}
\[
\inference{
}{
    \type{\cc}{\tf}
}[\TFld]
\qquad
\inference{
}{
    \type{b}{\tbool}
}[\TBool]
\qquad
\inference{\typ \in \{\tf, \tbool\}}{
    \type{\var[\typ]}{\typ}
}[\TVar]
\]
\[
\inference{
  \type{\ee_1}{\tf} \quad
  \type{\ee_2}{\tf}
}{
  \type{\ee_1 = \ee_2}{\tbool}
}[\TEq]
\qquad
\inference{
    \type{\ee_1}{\tf} \quad
    \type{\ee_2}{\tf} \quad
    \mops \in \{+, -, \ast, /\}
}{
    \type{\ee_1 \mops \ee_2}{\tf}
}[\TBinOpF]
\]
\[
\inference{
    \type{\ee_1}{\tbool} \quad
    \type{\ee_2}{\tbool} \quad
    \mops \in \{\land, \lor, \lxor\}
}{
    \type{\ee_1 \mops \ee_2}{\tbool}
}[\TBinOpBool]
\qquad
\inference{
  \type{\ee}{\tf}
}{
  \type{\isZero \ee}{\tbool}
}[\TZero]
\]
\[
\inference{
  \type{\ee}{\tbool}
}{
  \type{\boolToF \ee}{\tf}
}[\TCast]
\qquad
\inference{}{
    \type{\nil}{\tvec{\typ}{0}}
}[\TNil]
\qquad
\inference{
  \type{\ee_h}{\typ} \quad
  \type{\ee_t}{\tvec{\typ}{n}}
}{
  \type{\ee_h :: \ee_t}{\tvec{\typ}{(n+1)}}
}[\TCons]
\]
\judgmentheader{}{\holds{\ass}}
\[
  \inference{
    \type{\ee}{\typ} \quad \typ \in \{\tf,\tbool\}
  }{
    \holds{\nonZeroA{\ee}}
  }[\TNonZeroA]
\qquad
  \inference{
    \type{\ee_1}{\tf} \quad \type{\ee_2}{\tf}
  }{
    \holds{\eqlA{\ee_1}{\ee_2}}
  }[\TEqA]
\]
\[
  \inference{
    \type{\ee}{\typ} \quad \typ \in \{\tf,\tbool\}
  }{
    \holds{\booleanA{\ee}}
  }[\TBoolA]
\]
\caption{Typing rules for \plink{}}\label{fig:plink-typing}
\end{figure}

%% file: semantics.tex
\section{Semantic rules for \plink{} and \plinkIR{}}\label{app:semantics}

\Cref{fig:semantics} below presents the big-step semantics of the high-level \plink{} language:

\begin{figure}[H]
\judgmentheader{\plink{} semantics}{\sem{\rho}{\ee}{\uu}}
\[
  \inference{}{\sem{\rho}{\cc}{\cc}}[\EFld]
  \quad
  \inference{}{\sem{\rho}{\mtrue}{1}}[\ETrue]
  \quad
  \inference{}{\sem{\rho}{\mfalse}{0}}[\EFalse]
\]
\[
  \inference{\rho(\var[\tf]) = \cc}{\sem{\rho}{\var[\tf]}{\cc}}[\EVarFld]
  \quad
  \inference{\rho(\var[\tbool]) = c \quad c \in \{0,1\}}
  {\sem{\rho}{\var[\tbool]}{c}}[\EVarBool]
\]
\[
  \inference{
    \sem{\rho}{\ee_1}{\uu_1} \quad \sem{\rho}{\ee_2}{\uu_2}
  }{
    \sem{\rho}{\ee_1 = \ee_2}{\ite{\uu_1 = \uu_2}{\mtrue}{\mfalse}}
  }[\EEq]
\quad
\inference{
  \sem{\rho}{\ee_1}{\uu_1} \quad \sem{\rho}{\ee_2}{\uu_2}
}{
  \sem{\rho}{\ee_1 \mops \ee_2}{\uu_1 \mops_{\F} \uu_2}
}[\EBinOp]
\]
\[
\inference{
  \sem{\rho}{\ee}{\uu}
}{
  \sem{\rho}{\isZero{\ee}}
  {\ite{\uu = 0}{\mtrue}{\mfalse}}
}[\EZero]
\quad
\inference{
  \sem{\rho}{\ee}{\uu}
}{
  \sem{\rho}{\boolToF{\ee}}{\uu}
}[\ECast]
\]
\[
  \inference{}{\sem{\rho}{\nil}{\nil}}[\ENil]
  \quad
  \inference{
    \sem{\rho}{\ee_h}{\uu_h} \quad
    \sem{\rho}{\ee_t}{\uu_t}
  }{
    \sem{\rho}{\ee_h :: \ee_t}{\uu_h :: \uu_t}
  }[\ECons]
\]
\judgmentheader{}{\holds[\rho]{\ass}}
\[
  \inference{\sem{\rho}{\ee}{\uu} \quad \uu \neq 0}
  {\holds[\rho]{\nonZeroA{\ee}}}[\ENonZeroA]
  \quad
  \inference{\sem{\rho}{\ee_1}{\uu} \quad \sem{\rho}{\ee_2}{\uu}}
  {\holds[\rho]{\eqlA{\ee_1}{\ee_2}}}[\EEqA]
\]
\[
  \inference{\sem{\rho}{\ee}{\uu} \quad \uu \in \{0,1\}}
  {\holds[\rho]{\booleanA{\ee}}}[\EBoolA]
\]
\caption{Semantics of the \plink{} Language}\label{fig:semantics}
\end{figure}

\Cref{fig:semantics-ir} below shows the semantic rules for the intermediate representation language \plinkIR{}.

\begin{figure}[H]

\judgmentheader{\plinkIR{} semantics (valuation coherence)}{\holds[\sigma]{\labe}}
\[
\inference{}{\holds[\sigma]{\wire{j}}}[\CWire]
\quad
\inference{\sigma(j) = \cc}{\holds[\sigma]{(\cc,j)}}[\CFld]
\quad
\inference{
  \holds[\sigma]{\labe_1} \quad
  \sigma(w) \cdot \val(\labe_2) = 1 \\
  \holds[\sigma]{\labe_2} \quad
  \sigma(j) = \val(\labe_1) /_{\F} \val(\labe_2)
}{
  \holds[\sigma]{(\labe_1 / \labe_2, w, j)}
}[\CDiv]
\]
\[
\inference{
  \holds[\sigma]{\labe_1} \quad
  \sigma(j) = \val(\labe_1) \mops_{\F} \val(\labe_2) \\
  \holds[\sigma]{\labe_2} \quad
  \mops \in \{+, -, \ast, \land, \lor, \lxor\}
}{
  \holds[\sigma]{(\labe_1 \mops \labe_2, j)}
}[\CBinOp]
\quad
\inference{\sigma(j) = \ite{\bb}{1}{0}}{\holds[\sigma]{(\bb,j)}}[\CBool]
\]
\[
\inference{}{\holds[\sigma]{(\var[\tf], j)}}[\CVarF]
\quad
\inference{\sigma(j) \in \{0,1\}}{\holds[\sigma]{(\var[\tbool], j)}}[\CVarBool]
\]
\[
\inference{
  \holds[\sigma]{\labe} \quad
  \sigma(j) \in \{0,1\} \quad
  \val(\labe) \cdot \sigma(j) = 0 \\
  \ite{\val(\labe) = 0}{\sigma(j) = 1}
  {\sigma(j) = 0 \wedge \sigma(w) \cdot \val(\labe) = 1}
}{
  \holds[\sigma]{(\isZero{\labe}, w, j)}
}[\CZero]
\]
\[
  \inference{}{\holds[\sigma]{\nil}}[\CNil]
  \quad
  \inference{
    \holds[\sigma]{\labe_1} \quad \holds[\sigma]{\labe_2}
  }{
    \holds[\sigma]{\labe_1 :: \labe_2}
  }[\CCons]
  \quad
  \inference{
    \holds[\sigma]{\labe}
  }{
    \holds[\sigma]{\boolToF{\labe}}
  }[\CCast]
\]
\judgmentheader{}{\holds[\sigma]{\laba}}
\[
  \inference{
    \holds[\sigma]{\labe} \\
    \val(\labe) \cdot \sigma(w) = 1
  }{
    \holds[\sigma]{(\nonZeroA{\labe}, w)}
  }[\CNonZeroA]
  \quad
  \inference{
    \holds[\sigma]{\labe_1} \quad
    \holds[\sigma]{\labe_2} \\
    \val(\labe_1) = \val(\labe_2)
  }{
    \holds[\sigma]{\eqlA{\labe_1}{\labe_2}}
  }[\CEqA]
\]
\[
  \inference{
    \holds[\sigma]{\labe} \\
    \val(\labe) \in \{0,1\}
  }{
    \holds[\sigma]{\booleanA{\labe}}
  }[\CBoolA]
\]
\caption{Valuation-Coherence of the \plinkIR{} Language}\label{fig:semantics-ir}
\end{figure}

%% file: labeling.tex
\section{Labeling rules for \plink{}}\label{sec:labeling}
\Cref{fig:labeling} presents the labeling rules for the \plink{} language,
which are completely straightforward.

Notice how all rules for scalar expressions introduce a new ``output'' wire, except for
\LVarA{} (because in that case a wire has already been assigned to the variable)
and for \LCast{} (because semantically it is a no-op).
Also note how rules \LDiv{}, \LZero{} and \LNonZeroA{} introduce a fresh ``witness'' wire \(w\).

\begin{figure}[H]
  \judgmentheader{Labeling}{\labeling{\Lambda}{p}{\star{\labp}}{\Lambda}}
  \[
    \inference{
      \labelingStar{\Lambda}{\listof{\ass}}{\listof{\laba}}{\Lambda'} \quad
      \labeling{\Lambda'}{\ee}{\labe}{\Lambda''}
    }{\labeling{\Lambda}{\pr{\ee}{\listof{\ass}}}
      {\listof{\laba} + \labe}{\Lambda''}}
    [\LProg]
  \]
  \judgmentheader{}{\labeling{\Lambda}{\ee}{\labe}{\Lambda}}
  \[
    \inference{j \fresh}{\labeling{\Lambda}{\cc}{(\cc, j)}{\Lambda}}[\LFld]
    \qquad
    \inference{j \fresh}{\labeling{\Lambda}{\bb}{(\bb, j)}{\Lambda}}[\LBool]
  \]
  \[
    \inference{\Lambda(\var) = j}{
      \labeling{\Lambda}{\var}{\wire{j}}{\Lambda}}[\LVarA]
  \qquad
    \inference{
      \mops \in \{+, -, \ast, \land, \lor, \lxor\}\quad
      j \fresh \\
      \labeling{\Lambda}{\ee_1}{\labe_1}{\Lambda'} \quad
      \labeling{\Lambda'}{\ee_2}{\labe_2}{\Lambda''}
    }{
      \labeling{\Lambda}{\ee_1 \mops \ee_2}{(\labe_1 \mops \labe_2, j)}
      {\Lambda''}}[\LBinOp]
  \]
  \[
    \inference{\var \notin \dom(\Lambda) \quad j \fresh}{
      \labeling{\Lambda}{\var}{(\var, j)}{\Lambda, \map{\var}{j}}}
    [\LVarB]
    \qquad
    \inference{
    \labeling{\Lambda}{\isZero{(\ee_1 - \ee_2)}}{\labe}{\Lambda'}
    }{
      \labeling{\Lambda}{(\ee_1 = \ee_2)}{\labe}{\Lambda'}
    }[\LEq]
  \]
  \[
    \inference{
      j,w \fresh \\
      \labeling{\Lambda}{\ee_1}{\labe_1}{\Lambda'} \quad
      \labeling{\Lambda'}{\ee_2}{\labe_2}{\Lambda''}
    }{
      \labeling{\Lambda}{\ee_1 / \ee_2}{(\labe_1 / \labe_2, w, j)}
      {\Lambda''}}[\LDiv]
  \]
  \[
    \inference{\labeling{\Lambda}{\ee}{\labe}{\Lambda'} \quad j,w \fresh
    }{
      \labeling{\Lambda}{\isZero{\ee}}{(\isZero{\labe},w,j)}{\Lambda'}
    }[\LZero]
  \]
  \[
    \inference{\labeling{\Lambda}{\ee}{\labe}{\Lambda'}}
    {\labeling{\Lambda}{\boolToF{\ee}}{\boolToF{\labe}}{\Lambda'}}
    [\LCast]
  \]
  \[
    \inference{}{\labeling{\Lambda}{\nil}{\nil}{\Lambda}}[\LNil]
    \qquad
    \inference{\labeling{\Lambda}{\ee_1}{\labe_1}{\Lambda'} \quad
      \labeling{\Lambda'}{\ee_2}{\labe_2}{\Lambda''}}{
      \labeling{\Lambda}{\ee_1 :: \ee_2}{\labe_1 :: \labe_2}{\Lambda''}
  }[\LCons]
  \]
  \judgmentheader{}{\labeling{\Lambda}{\ass}{\laba}{\Lambda}}
  \[
    \inference{\labeling{\Lambda}{\ee}{\labe}{\Lambda'} \quad
      w \fresh}{
      \labeling{\Lambda}{\nonZeroA{\ee}}{(\nonZeroA{\labe}, w)}{\Lambda'}}
    [\LNonZeroA]
  \]
  \[
    \inference{\labeling{\Lambda}{\ee}{\labe}{\Lambda'}}{
      \labeling{\Lambda}{\booleanA{\ee}}{\booleanA{\labe}}{\Lambda'}}
    [\LBoolA]
  \quad
    \inference{\labeling{\Lambda}{\ee_1}{\labe_1}{\Lambda'} \quad
      \labeling{\Lambda'}{\ee_2}{\labe_2}{\Lambda''}
    }{
      \labeling{\Lambda}{\eqlA{\ee_1}{\ee_2}}{\eqlA{\labe_1}{\labe_2}}
      {\Lambda''}
    }[\LEqA]
  \]
  \caption{Labeling rules}\label{fig:labeling}
\end{figure}

%% file: compilation.tex
\section{Compilation rules for \plinkIR{}}\label{app:compilation}

\begin{figure}[H]
  \judgmentheader{Compiling}{\(\C : \labe \to \mCS\)}
\[
  \begin{array}{rcl}
    \C(\wire{j}) & \eqdef & \epsilon \\
    \C(\cc, j) &\eqdef&
    \left\{
      0 \cdot x_0 + 0 \cdot x_0 -1 \cdot x_j + 0 \cdot (x_0 \cdot x_0) + \cc = 0
     \right. \\
    \C(\mtrue, j) &\eqdef&
    \left\{
      0 \cdot x_0 + 0 \cdot x_0 -1 \cdot x_j + 0 \cdot (x_0 \cdot x_0) + 1 = 0 \quad \mathcomment{constant\ 1}
     \right. \\
    \C(\mfalse, j) &\eqdef&
    \left\{
      0 \cdot x_0 + 0 \cdot x_0 -1 \cdot x_j + 0 \cdot (x_0 \cdot x_0) + 0 = 0 \quad \mathcomment{constant\ 0}
     \right. \\
    \C(\var[\tf], j) & \eqdef & \epsilon \\
    \C(\var[\tbool], j) & \eqdef &
    \left\{
      -1 \cdot x_j + 0 \cdot x_j + 0 \cdot x_0 + 1 \cdot (x_j \cdot x_j) + 0 = 0
    \right. \\
    \C(\labe_1 + \labe_2, j) & \eqdef &
    \begin{cases}
      \C(\labe_1); \C(\labe_2) \\
      1 \cdot x_{\iota(\labe_1)} + 1 \cdot x_{\iota(\labe_2)} -1 \cdot x_j +0 \cdot (x_{\iota(\labe_1)} \cdot x_{\iota(\labe_2)}) + 0 = 0
    \end{cases} \\
    \C(\labe_1 - \labe_2, j) & \eqdef &
    \begin{cases}
      \C(\labe_1); \C(\labe_2) \\
      1 \cdot x_{\iota(\labe_1)} - 1 \cdot x_{\iota(\labe_2)} -1 \cdot x_j +0 \cdot (x_{\iota(\labe_1)} \cdot x_{\iota(\labe_2)}) + 0 = 0
    \end{cases} \\
    \C(\labe_1 \ast \labe_2, j) & \eqdef &
    \begin{cases}
      \C(\labe_1); \C(\labe_2) \\
      0 \cdot x_{\iota(\labe_1)} + 0 \cdot x_{\iota(\labe_2)} -1 \cdot x_j +1 \cdot (x_{\iota(\labe_1)} \cdot x_{\iota(\labe_2)}) + 0 = 0
    \end{cases} \\
    \C(\labe_1 / \labe_2, w, j) & \eqdef &
    \begin{cases}
      \C(\labe_1); \C(\labe_2) \\
      0 \cdot x_{\iota(\labe_2)} + 0 \cdot x_j -1 \cdot x_{\iota(\labe_1)} + 1 \cdot (x_{\iota(\labe_2)} \cdot x_j) + 0 = 0 \\
      0 \cdot x_{\iota(\labe_2)} + 0 \cdot x_w + 0 \cdot x_0 + 1 \cdot (x_{\iota(\labe_2)} \cdot x_w) -1 = 0 \\
    \end{cases} \\
    \C(\labe_1 \land \labe_2, j) & \eqdef &
    \begin{cases}
      \C(\labe_1); \C(\labe_2) \\
      0 \cdot x_{\iota(\labe_1)} + 0 \cdot x_{\iota(\labe_2)} -1 \cdot x_j +1 \cdot (x_{\iota(\labe_1)} \cdot x_{\iota(\labe_2)}) + 0 = 0
    \end{cases} \\
    \C(\labe_1 \lor \labe_2, j) & \eqdef &
    \begin{cases}
      \C(\labe_1); \C(\labe_2) \\
      1 \cdot x_{\iota(\labe_1)} + 1 \cdot x_{\iota(\labe_2)} -1 \cdot x_j -1 \cdot (x_{\iota(\labe_1)} \cdot x_{\iota(\labe_2)}) + 0 = 0
    \end{cases} \\
    \C(\labe_1 \lxor \labe_2, j) & \eqdef &
    \begin{cases}
      \C(\labe_1); \C(\labe_2) \\
      1 \cdot x_{\iota(\labe_1)} + 1 \cdot x_{\iota(\labe_2)} -1 \cdot x_j -2 \cdot (x_{\iota(\labe_1)} \cdot x_{\iota(\labe_2)}) + 0 = 0
    \end{cases} \\
    \C(\isZero{\labe}, w, j) & \eqdef &
    \begin{cases}
      \C(\labe) \\
      0 \cdot x_{\iota(\labe)} + 0 \cdot x_j + 0 \cdot x_0 -1 \cdot (x_{\iota(\labe)} \cdot x_j) + 0 = 0 \\
      0 \cdot x_{\iota(\labe)} + 0 \cdot x_w -1 \cdot x_j -1 \cdot (x_{\iota(\labe)} \cdot x_w) + 1 = 0
    \end{cases} \\
    \C(\boolToF{\labe}) & \eqdef & \left\{ \C(\labe) \right. \\
    \C(\nil) & \eqdef & \epsilon \\
    \C(\labe_1 :: \labe_2) & \eqdef & \left\{ \C(\labe_1); \C(\labe_2) \right. \\
    \C(\nonZeroA{\labe}, w) & \eqdef &
    \begin{cases}
      \C(\labe) \\
      0 \cdot x_{\iota(\labe)} + 0 \cdot x_w + 0 \cdot x_0 + 1 \cdot (x_{\iota(\labe)} \cdot x_w) -1 = 0
    \end{cases} \\
    \C(\booleanA{\labe}) & \eqdef &
    \begin{cases}
      \C(\labe) \\
      -1 \cdot x_{\iota(\labe)} + 0 \cdot x_{\iota(\labe)} + 0 \cdot x_0 + 1 \cdot (x_{\iota(\labe)} \cdot x_{\iota(\labe)}) + 0 = 0
    \end{cases} \\
    \C(\eqlA{\labe_1}{\labe_2}) & \eqdef &
    \begin{cases}
      \C(\labe_1); \C(\labe_2) \\
      1 \cdot x_{\iota(\labe_1)} -1 \cdot x_{\iota(\labe_2)} + 0 \cdot x_0 + 0 \cdot (x_{\iota(\labe_1)} \cdot x_{\iota(\labe_2)}) + 0 = 0
    \end{cases} \\
  \end{array}
\]
  \caption{Compilation rules}\label{fig:compilation}
\end{figure}

%% file: proof-efforts.tex
\section{Proof effort for each proven property}

\begin{tabular}[ht]{ccc}
  \toprule
  Property Type & Property & LoC \\
  \midrule
  Types & Types & 0 (fully automatic) \\
  \midrule
  Values & Booleanity & 1 \\
  Values & Bound & ? \\
  \midrule
  Functional correctness & \hask{rotate} & 10 (lemmas) + 8 (proof) \\
  Functional correctness & ? & ? \\
  \midrule
  Pre/post conditions & Padding & 2 \\
  Pre/post conditions & ? & ? \\
  \midrule
  Consistency of internal data & Poseidon2 parameters & 0 \\
  \bottomrule
\end{tabular}